\documentclass[11pt,a4paper]{amsart}
\usepackage[margin=2.5cm]{geometry}
\usepackage[T1]{fontenc}
\usepackage{amssymb,mathtools}
\usepackage[authoryear]{natbib}
\usepackage{graphicx,booktabs,array}
\usepackage{placeins,enumitem}
\usepackage{algorithm,algpseudocode}
\usepackage{microtype}
\usepackage{hyperref}
\hypersetup{hidelinks,hypertexnames=false}
\numberwithin{equation}{section}

\theoremstyle{plain}
\newtheorem{theorem}{Theorem}[section]
\newtheorem{proposition}[theorem]{Proposition}
\newtheorem{corollary}[theorem]{Corollary}
\newtheorem{lemma}[theorem]{Lemma}
\theoremstyle{definition}
\newtheorem{assumption}[theorem]{Assumption}

\theoremstyle{remark}
\newtheorem{remark}[theorem]{Remark}

\newcommand{\R}{\mathbb R}
\newcommand{\E}{\mathbb E}
\newcommand{\PP}{\mathbb P}
\newcommand{\cD}{\mathcal D}
\newcommand{\cF}{\mathcal F}
\newcommand{\cG}{\mathcal G}
\newcommand{\cH}{\mathcal H}

\newcommand{\cZ}{\mathcal Z}
\newcommand{\cB}{\mathcal B}
\newcommand{\norm}[1]{\left\lVert#1\right\rVert}
\newcommand{\cS}{\mathcal S}
\newcommand{\cR}{\mathcal R}
\newcommand{\cC}{\mathcal C}
\newcommand{\cN}{\mathcal N}
\newcommand{\fb}{\mathfrak b}
\newcommand{\Hl}{H_\Lambda}
\newcommand{\Hoff}{H^{\rm off}}
\newcommand{\Hblk}{H^{\rm blk}}
\newcommand{\tn}[1]{|\!|\!|#1|\!|\!|}
\newcommand{\Lx}[1]{\norm{#1}_{L^2_\xi}}
\newcommand{\ee}{\mathfrak e}
\newcommand{\ww}{\mathfrak w}
\newcommand{\cA}{\mathcal A}

\begin{document}
\title{Parareal with Incomplete Block Waveform Relaxation for Stochastic $L^2$-Boosting}
\author{Duc-Quang Bui}
\address{Laboratoire Manceau de Math\'ematiques, Le Mans Universit\'e, France}
\email{duc\_quang.bui@univ-lemans.fr}
\date{}

\begin{abstract}
Stochastic $L^2$-boosting with a small learning rate requires a very long sequence of dependent updates, and when the features are stored on different machines every update requires communication. We propose a parallel algorithm that decomposes the computation both in boosting time and across blocks of features. The Parareal algorithm distributes the time interval over processors, and on each time subinterval the coefficient blocks are updated by block-Jacobi waveform relaxation, so that the blocks communicate only once per relaxation step instead of at every boosting step. Following the coupling of Parareal with incomplete Schwarz waveform relaxation, only a few relaxation steps are performed per Parareal iteration, starting from the waveform computed at the previous iteration. Because this method no longer terminates after finitely many useful iterations, we prove its convergence in the number of Parareal iterations and show that a logarithmic number of iterations preserves the statistical properties of the sequential algorithm, including validation-based early stopping. Experiments on simulated data and on a real data set with strongly correlated features show that the method requires substantially less parallel work than waveform relaxation alone. Timings on one machine, with the features distributed over processes and the latency and bandwidth of a network emulated for each exchange, show that the method, which uses more processes than the reference methods, is much faster than distributed sequential boosting once each exchange takes tens of microseconds or more.
\end{abstract}

\maketitle

\section{Introduction}\label{sec:intro}

Stochastic $L^2$-boosting fits a regression function by a long sequence of small steps, each taken along a weak learner built from a random draw such as a randomly selected coordinate or subsample \citep{Friedman2002,BuhlmannYu2003}. We consider componentwise linear boosting, in which each weak learner is a linear function of a single feature, so that the fitted model is a linear model whose coefficients evolve along the boosting path \citep{Buhlmann2006,BuhlmannHothorn2007}. This form of boosting is widely used for variable selection and regularized estimation in statistics, for instance through the R package mboost \citep{HofnerEtAl2014}. As the learning rate tends to zero, the path of fitted coefficients approaches the solution of an ordinary differential equation in boosting time \citep{DombryEsstafa2024,DombryDuchamps2024}, and \citet{BuiEsstafaJoint2026} describe the joint fluctuations of this path due to sampling and to the random learners, together with their consequences for validation-based early stopping. Small learning rates are favoured for statistical accuracy, but they make the computation long: the number of steps is of the order of $n^{3/2}$ for $n$ observations in the regime studied by \citet{BuiParareal2026}, and each step depends on the previous one.

The cost becomes more severe when the features are not stored on one machine. Feature-wise, or vertical, partitions of the data arise in distributed coordinate methods for large problems \citep{RichtarikTakac2016,JaggiEtAl2014,SmithEtAl2018}, and in vertical federated learning, where different organizations hold different features of the same individuals and boosting is a standard model \citep{ChengEtAl2021,FuEtAl2022}. In this setting, every boosting step needs information held by the other machines, so that a sequential run requires one exchange of data per step, and the waiting time for these exchanges, rather than the arithmetic, determines the computing time. Distributed solvers for least squares do not remove this difficulty, because the object of interest is not the least-squares solution. The regularization of boosting comes from stopping the path early, at a time chosen by validation \citep{BuhlmannYu2003,YaoRosascoCaponnetto2007}, and a solver that converges to the least-squares solution along a different path does not produce the boosting estimator. The whole boosting path, or at least its part up to the selected time, must therefore be computed.

Two classical ideas reduce this sequential dependence. The Parareal algorithm of \citet{LionsMadayTurinici2001} divides the time interval into subintervals, computes accurate solutions on all subintervals simultaneously from approximate initial values, and corrects these initial values by an inexpensive sequential solver; see \citet{GanderVandewalle2007} for its convergence analysis. \citet{BuiParareal2026} applied it in boosting time, reusing the random draws of the sequential algorithm on every subinterval, and showed that a single Parareal iteration already preserves the statistical limits of sequential boosting. Waveform relaxation, on the other hand, decomposes a system of differential equations into blocks of unknowns, integrates each block over a whole time window with the other blocks fixed at their previous values, and repeats this process until convergence \citep{GanderStuart1998}. Its convergence is slow when the blocks are strongly coupled, and optimized Schwarz waveform relaxation accelerates it by adding a Robin term to the transmission conditions between the blocks \citep{GanderHalpern2007}. Both ideas can be combined: Parareal can use waveform relaxation to compute its accurate solutions, and the relaxation need not be iterated to convergence at each Parareal iteration \citep{MadayTurinici2005,GanderJiangLi2013, GanderJiangSong2019}. \citet{BuiJaphetMadayOmnes2022} analysed such a coupling of Parareal with incomplete optimized Schwarz waveform relaxation for parabolic equations, in which each Parareal iteration performs only a few relaxation steps, starting from the interface data computed at the previous iteration.

In this paper, we develop this coupling for stochastic $L^2$-boosting. The coefficients are divided into blocks, for instance one block per machine, and on each time subinterval the blocks are updated by block-Jacobi waveform relaxation: each block performs all the boosting steps of the subinterval with the other blocks fixed at their previous waveform, and the blocks exchange their waveforms once per relaxation step. A diagonal shift added to the block-diagonal part of the Gram matrix plays the role of the Robin parameter. Each Parareal iteration performs a fixed number of relaxation steps, starting from the waveform of the previous iteration, and uses the same random draws as the sequential algorithm, so that the limit of the iteration is the sequential boosting path itself.

This choice has a theoretical price. Classical Parareal reproduces the sequential path exactly after as many iterations as there are subintervals, but with an incomplete relaxation this property only holds after a number of iterations proportional to the total number of boosting steps, which is useless in practice. Convergence in the number of Parareal iterations therefore has to be proved. For learners that update one randomly drawn coordinate, we show by an energy estimate in the spirit of \citet{BuiJaphetMadayOmnes2022} that the iteration converges in conditional mean square for every number of relaxation steps per iteration, as soon as the shift makes the block splitting convergent. The argument relies on the fact that the waveform reused from the previous iteration, although computed with the same random draws, depends at each boosting step only on the draws of the earlier steps. For general learners, including smooth nonlinear learners that fit a penalized coefficient to the residual, we show that the error decreases geometrically with the number of Parareal iterations once the number of relaxation steps per iteration exceeds a threshold. This threshold depends on the length of the subintervals and on the coupling between the blocks, but not on the number of boosting steps, because waveform relaxation converges superlinearly on bounded time intervals. Neither result requires the Gram matrix to be well conditioned, which matters for real data with strongly correlated features. We then show that a number of Parareal iterations of the order of the logarithm of the inverse learning rate makes the numerical error negligible at the scales of the statistical limits of \citet{BuiEsstafaJoint2026}, so that the coupled algorithm has the same limiting behaviour as sequential boosting for the fitted path, the time selected by validation and the corresponding fitted value.

The experiments compare the method with block waveform relaxation alone, which is the natural alternative when the features are distributed, on simulated designs with strongly correlated features and on the superconductivity data of \citet{Hamidieh2018}, whose $81$ features are nearly collinear across blocks. In all cases, the coupled method reaches the statistical accuracy with several times less parallel work than waveform relaxation alone, even when the latter starts from the solution of the inexpensive sequential solver. We also measure elapsed times on one machine, with the features distributed over processes and the cost of each exchange emulated for network latencies ranging from shared memory to communication between sites, assuming an independent link between any two communicating processes. When each exchange takes tens of microseconds or more, the coupled method, which uses $M$ times as many processes as the reference methods, is the fastest of the methods compared, by large factors over distributed sequential boosting and by factors of three to six over waveform relaxation alone. On the real data, the coupled method gives a close approximation to the fitted coefficients and test error of sequential boosting, and its advantage is maintained when the sample size is nearly tripled, with the same number of iterations.

Section~\ref{sec:setting} describes stochastic boosting, the Parareal algorithm in boosting time, the block waveform relaxation and the coupled algorithm. Section~\ref{sec:main} states and proves the convergence results and their statistical consequences. Section~\ref{sec:numerical} presents the numerical experiments.

\section{Setting and algorithm}\label{sec:setting}

\subsection{Stochastic \texorpdfstring{$L^2$}{L2}-boosting}\label{subsec:boosting}

Let $(X_i,Y_i)\in\R^p\times\R$, $i=1,\dots,n$, be training observations, generating the sigma-field $\cD_n$, and let
\[
H_n=\frac1n\sum_{i=1}^nX_iX_i^\top,\qquad b_n=\frac1n\sum_{i=1}^nX_iY_i .
\]
Boosting updates a coefficient vector $x\in\R^p$ along a random direction $\widehat F(x,\xi)$, where the learner draw $\xi$ is random and the map $\widehat F$ may depend on the training data. At each step we average $B\ge1$ draws. The draws $\xi_{\ell,r}$, $1\le\ell\le N$, $1\le r\le B$, are independent and identically distributed conditionally on $\cD_n$; we write $\E_\xi$ for the expectation over the draws conditionally on $\cD_n$, and $\Lx{Y}=(\E_\xi|Y|^2)^{1/2}$, where $|\cdot|$ is the Euclidean norm and $\norm{\cdot}$ the induced matrix norm. Starting from a deterministic $\beta_0$, the sequential boosting iterates with learning rate $\lambda$ are
\begin{equation}\label{eq:boost}
\Theta_0=\beta_0,\qquad \Theta_{\ell+1}=\Theta_\ell+\frac\lambda B\sum_{r=1}^B\widehat F(\Theta_\ell,\xi_{\ell+1,r}), \qquad 0\le\ell<N,
\end{equation}
and the boosting path $\Theta$ is their piecewise linear interpolation, with $\Theta(\ell\lambda)=\Theta_\ell$, on the boosting time interval $[0,T]$ with $T=N\lambda$. The conditional mean $f(x)=\E_\xi\widehat F(x,\xi)$ is the mean field, and the scale $s_n=\sqrt{\lambda/B}$ of the fluctuations of $\Theta$ around the solution of $\dot x=f(x)$ is called the learner-noise scale.

We use two learners, which both depend on $x$ only through the residual vector $b_n-H_nx$ of the least-squares criterion.
\begin{itemize}
\item The \emph{coordinate learner} draws a coordinate $\iota$ with probability $\PP(\iota=c)=\pi_c>0$ and moves along it: $\widehat F(x,\iota)=D(\iota)(b_n-H_nx)$ with $D(\iota)=\pi_\iota^{-1}e_\iota e_\iota^\top$, where $e_c$ is the $c$th unit vector. Its mean field is $f(x)=b_n-H_nx$.
\item The \emph{residual-fitting learner} draws $\iota$ uniformly and fits a penalized coefficient of feature $\iota$ to the current residual: $\widehat F(x,\iota)=p\,\alpha e_\iota$, where $\alpha=\varphi_\iota\bigl((b_n-H_nx)_\iota\bigr)$ minimizes $\frac1{2n}\sum_i(Y_i-X_i^\top x-aX_{i\iota})^2+\frac{a_2}2a^2+\frac{a_4}4a^4$ over $a\in\R$. Equivalently, $\varphi_c(s)$ is the unique real solution of $(H_{n,cc}+a_2)\alpha+a_4\alpha^3=s$. The penalties $a_2,a_4>0$ make the update a smooth nonlinear function of $x$.
\end{itemize}
Both learners have the form $\widehat F(x,\xi)=\Phi(b_n-H_nx,\xi)$, where coordinate $c$ of $\Phi(r,\xi)$ depends on $r$ only through $r_c$. Boosting with regression trees updates a function rather than a vector of coefficients, and it is outside the scope of this paper.

\subsection{Parareal in boosting time}\label{subsec:parareal}

Fix $M\ge2$ and divide $[0,T]$ into the subintervals $[T_j,T_{j+1}]$, with $T_j=j\Delta$ and $\Delta=T/M$, each containing $L$ boosting steps, so that $N=ML$ and $\lambda=\Delta/L$. The fine propagator $\cF_j$ performs the $L$ boosting steps of subinterval $j$ with the stored draws of these steps: for a starting state $x$, it computes
\[
z_0=x,\qquad z_{\ell+1}=z_\ell+\frac\lambda B\sum_{r=1}^B\widehat F(z_\ell,\xi_{jL+\ell+1,r}), \qquad 0\le\ell<L,
\]
and returns $\cF_j(x)=z_L$. We write $\cF_{j,u}(x)$, $0\le u\le\Delta$, for the piecewise linear interpolation of these iterates at time $T_j+u$, so that the boosting path satisfies $\Theta(T_j+u)=\cF_{j,u}(\Theta(T_j))$. The coarse propagator $\cG$ performs $J$ explicit Euler steps of size $\tau=\Delta/J$ for the mean field: $y_0=x$, $y_{k+1}=y_k+\tau f(y_k)$, and $\cG(x)=y_J$. Given the training data, $\cG$ is deterministic and much cheaper than $\cF_j$ when $J\ll L$.

The Parareal approximations $U_j^{(K)}$ of $\Theta(T_j)$ start from the coarse prediction $U_0^{(0)}=\beta_0$, $U_{j+1}^{(0)}=\cG(U_j^{(0)})$, and are updated by
\begin{equation}\label{eq:parareal}
U_0^{(K+1)}=\beta_0,\qquad U_{j+1}^{(K+1)}=\cG\bigl(U_j^{(K+1)}\bigr)+\cF_j\bigl(U_j^{(K)}\bigr)-\cG\bigl(U_j^{(K)}\bigr), \qquad 0\le j<M .
\end{equation}
At each Parareal iteration, the $M$ fine propagations $\cF_j(U_j^{(K)})$ are computed simultaneously, and the coarse propagator is then applied sequentially. A continuous path is obtained on each subinterval by correcting the fine path linearly so that it matches the Parareal values at both ends:
\begin{equation}\label{eq:bridge}
\Theta^{(K,M)}(T_j+u)=\cF_{j,u}\bigl(U_j^{(K)}\bigr) +\frac u\Delta\bigl\{U_{j+1}^{(K)}-\cF_j\bigl(U_j^{(K)}\bigr)\bigr\},\qquad 0\le u\le\Delta .
\end{equation}
Because the fine propagators reuse the draws of the sequential algorithm, the iteration reproduces the boosting path exactly after $M$ iterations, and \citet{BuiParareal2026} shows that its error after $K$ iterations is of order $(s_n+\lambda+\tau)^{K+1}$.

Let $\cH_j$ be the sigma-field generated by the training data and the draws of the first $jL$ boosting steps. The draws of subinterval $j$ are independent of $\cH_j$ conditionally on $\cD_n$, and every quantity computed before time $T_j$ is $\cH_j$-measurable.

\subsection{Block splitting and waveform relaxation}\label{subsec:wr}

Partition the coordinates $\{1,\dots,p\}$ into $\fb\ge2$ blocks $\cC_1,\dots,\cC_\fb$, and write $x_i$ for the restriction of $x\in\R^p$ to $\cC_i$. For a symmetric matrix $H$, let $\Hblk$ be its block-diagonal part and $\Hoff=H-\Hblk$ the coupling between blocks. Given a symmetric nonnegative definite block-diagonal matrix $\Lambda$, called the shift, we split
\begin{equation}\label{eq:split}
H_n=\Hl-\cR,\qquad \Hl=H_n^{\rm blk}+\Lambda,\qquad \cR=\Lambda-H_n^{\rm off}.
\end{equation}
The shift plays the role of the Robin parameter in optimized Schwarz waveform relaxation. In the experiments $\Lambda=\mu I$ with a scalar $\mu\ge0$.

A waveform on subinterval $j$ is a sequence $w=(w_\ell)_{0\le\ell\le L}$ of states on its fine grid. One block-Jacobi waveform relaxation step, which we call a sweep, maps a starting state $x$ and a waveform $w$ to the waveform $\cS_j(x,w)=(z_\ell)_{0\le\ell\le L}$ defined by $z_0=x$ and
\begin{equation}\label{eq:sweep}
z_{\ell+1}=z_\ell+\frac{\lambda}{B}\sum_{r=1}^B \Phi\bigl(b_n-\Hl z_\ell+\cR w_\ell,\ \xi_{jL+\ell+1,r}\bigr),\qquad 0\le\ell<L .
\end{equation}
Since $\Hl$ is block diagonal and coordinate $c$ of $\Phi$ depends only on coordinate $c$ of the residual, block $i$ of $z$ evolves independently of the other blocks of $z$. It receives from the other blocks only the coupling term $(\cR w_\ell)_i=\Lambda_iw_{i,\ell}-\sum_{k\ne i}H_{n,ik} w_{k,\ell}$, which is computed from the previous waveform. The blocks can therefore be processed on different machines, which exchange their waveforms once per sweep. If $w_\ell=z_\ell$, the residual in~\eqref{eq:sweep} is $b_n-H_nz_\ell$, so that a waveform left unchanged by a sweep is the fine boosting trajectory started from $x$.

The convergence results only use the general form
\begin{equation}\label{eq:sweep-general}
z_{\ell+1}=z_\ell+\lambda\Psi_{jL+\ell+1}(z_\ell,w_\ell),
\end{equation}
where $\Psi_m$ depends on the draws of boosting step $m$ only, block $i$ of $\Psi_m(z,w)$ depends on $z$ only through $z_i$, and $\Psi_m(x,x)$ is the boosting update at $x$. This form also covers learners that are not functions of the residual, such as the smooth learners $\widehat F(x,\xi)=f(x)+\sigma(x)\xi$ of \citet{BuiParareal2026}: it suffices to define block $i$ of $\Psi_m(z,w)$ as $B^{-1}\sum_r\widehat F_i\bigl((z_i,w_{-i}),\xi_{m,r}\bigr) -\Lambda_i(z_i-w_i)$, where $(z_i,w_{-i})$ is the state whose block $i$ is $z_i$ and whose other blocks are those of $w$.

\subsection{Parareal with incomplete waveform relaxation}\label{subsec:algorithm}

We replace each fine propagator by $Q\ge1$ sweeps started from a given waveform $w$:
\[
w^{(0)}=w,\qquad w^{(q)}=\cS_j\bigl(x,w^{(q-1)}\bigr),\quad1\le q\le Q .
\]

\begin{proposition}\label{prop:nilpotent}
For all $x$, $w$ and $q\ge1$, the first $q$ values $w^{(q)}_0,\dots,w^{(q)}_{q-1}$ coincide with the fine boosting iterates started from $x$. In particular, $Q\ge L+1$ sweeps return $\cF_j(x)$ whatever the initial waveform.
\end{proposition}

\begin{proof}
Every sweep starts from $z_0=x$, which proves the claim for $\ell=0$. Step $\ell+1$ of sweep $q$ uses only $w^{(q)}_\ell$ and $w^{(q-1)}_\ell$, and when these two values are equal the sweep performs the boosting update. If the claim holds for $q-1$, then $w^{(q-1)}_\ell=w^{(q)}_\ell$ for $\ell\le q-2$, so the first $q-1$ steps of sweep $q$ are boosting updates. Induction on $q$ concludes.
\end{proof}

\begin{algorithm}[t]
\caption{Parareal with incomplete block waveform relaxation}\label{alg:pwr}
\begin{algorithmic}[1]
\Require $M,L,J,B$; blocks and shift $\Lambda$; number of sweeps $Q\ge1$; stored draws; number of iterations $K$
\State $U_0^{(0)}\gets\beta_0$;\quad $U_{j+1}^{(0)}\gets\cG(U_j^{(0)})$, $0\le j<M$
\Comment{coarse prediction}
\State $w_j^{0,0}\gets$ linear interpolation of $U_j^{(0)}$ and $U_{j+1}^{(0)}$ on the fine grid of subinterval $j$
\For{$k=0,1,\dots,K$}
\State $w_j^{k,q}\gets\cS_j\bigl(U_j^{(k)},w_j^{k,q-1}\bigr)$, $q=1,\dots,Q$
\Comment{in parallel over $j$ and blocks}
\If{$k=K$} \textbf{break} \EndIf
\State $U_0^{(k+1)}\gets\beta_0$;\quad
$U_{j+1}^{(k+1)}\gets\cG(U_j^{(k+1)})+w^{k,Q}_{j,L}-\cG(U_j^{(k)})$
\Comment{sequential correction}
\State $w_j^{k+1,0}\gets w_j^{k,Q}$ \Comment{initial guess for the next iteration}
\EndFor
\State \Return $\Theta^{(K,M,Q)}(T_j+u)=w_j^{K,Q}(T_j+u)+\dfrac u\Delta\bigl\{U^{(K)}_{j+1}-w^{K,Q}_{j,L}\bigr\}$, $0\le u\le\Delta$
\end{algorithmic}
\end{algorithm}

We call Algorithm~\ref{alg:pwr} the Parareal--Jacobi method, by analogy with the Parareal--OSWR method of \citet{BuiJaphetMadayOmnes2022}. It is the Parareal iteration~\eqref{eq:parareal} in which $\cF_j(U_j^{(K)})$ is replaced by the endpoint of the last waveform, and the path~\eqref{eq:bridge} is computed with the last waveform, $w_j^{K,Q}(\cdot)$ denoting its piecewise linear interpolation. The returned path is continuous and equals $U_j^{(K)}$ at $T_j$. The initial waveform uses only the coarse values at the ends of each subinterval as in \citet{BuiJaphetMadayOmnes2022}. At each iteration, the waveform of the previous iteration is the initial guess of the relaxation. It starts at $U_j^{(K)}$ rather than at the new value $U_j^{(K+1)}$, which causes no difficulty, because each sweep starts from $U_j^{(K+1)}$ and uses the previous waveform only through the coupling term. The method is consistent: its fixed points are given by the boosting path.

\begin{proposition}\label{prop:fixed}
If $(U^{(k)},w^{k,0})$ is left unchanged by one iteration of Algorithm~\ref{alg:pwr}, then $U_j^{(k)}=\Theta(T_j)$ and $w_j^{k,0}$ is the boosting path on subinterval $j$, for every $j$.
\end{proposition}

\begin{proof}
At such a fixed point, $w=w_j^{k,0}$ satisfies $w=\Phi_j^Qw$ with $\Phi_j=\cS_j(U_j^{(k)},\cdot)$. All elements of the cycle $w,\Phi_jw,\dots,\Phi_j^{Q-1}w$ take the value $U_j^{(k)}$ at $\ell=0$. If they agree up to step $\ell$, their images, which form the same cycle, agree up to step $\ell+1$. Hence $w=\Phi_jw$, and $w$ is the fine trajectory from $U_j^{(k)}$. The update of the endpoints then gives $U_{j+1}^{(k)}=\cF_j(U_j^{(k)})$, and induction from $U_0^{(k)}=\beta_0$ concludes.
\end{proof}

By Proposition~\ref{prop:nilpotent}, each sweep guarantees at least one additional exact grid value. Unlike classical Parareal, exactness of the whole path is therefore only guaranteed after of the order of $N/Q$ iterations, which is as expensive as the sequential algorithm, and convergence in the number of iterations must be established by estimates that do not depend on the number $L$ of boosting steps per subinterval.

\section{Convergence analysis}\label{sec:main}

\subsection{Convergence for every number of sweeps}\label{subsec:thmA}

We first consider the coordinate learner, for which the sweep reads $z_{\ell+1}=z_\ell+\lambda\widehat D_{jL+\ell+1}(b_n-\Hl z_\ell+\cR w_\ell)$ with $\widehat D_\ell=B^{-1}\sum_rD(\iota_{\ell,r})$, and the full-gradient learner $\widehat D_\ell\equiv I$ as a limiting case.

\begin{assumption}\label{ass:A}
The learner is the coordinate learner, and then $\nu=(\pi_{\min}^{-1}-1)/B$ with $\pi_{\min}=\min_c\pi_c$, or the full-gradient learner, and then $\nu=0$. The shift satisfies
\[
\Hl\succ0,\qquad H_n\preceq2\Hl,\qquad \lambda(1+\nu)\norm{\Hl}\le1 .
\]
\end{assumption}

The last condition is a step-size restriction, which holds for small learning rates. The convergence of the block splitting is measured by
\[
S_\Lambda=\Hl^{-1/2}H_n\Hl^{-1/2},\qquad \rho_\Lambda=\norm{I-S_\Lambda}=\norm{\Hl^{-1/2}\cR\,\Hl^{-1/2}} .
\]
Since $H_n\succeq0$, the condition $H_n\preceq2\Hl$ is equivalent to $\rho_\Lambda\le1$. It does not require $H_n$ to be positive definite. It remains to choose the shift.

\begin{remark}\label{rem:shift}
If $\Hblk\succ0$, the shift $\Lambda=(\fb/2-1)H_n^{\rm blk}$ always satisfies $H_n\preceq2\Hl$, because the Cauchy--Schwarz inequality gives $H_n\preceq\fb\,H_n^{\rm blk}$; for two blocks, no shift is needed. Without shift, the condition reads $H_n^{\rm off}\preceq H_n^{\rm blk}$, which fails when the blocks are strongly coupled. In practice, as for the Robin parameter in optimized Schwarz waveform relaxation, we choose a fixed scalar shift $\mu^\star$ that minimizes $\rho_{\mu I}$. For instance, if $H_n=(1-c)I+c\mathbf 1\mathbf 1^\top$ with blocks of size one, then $\rho_0=(p-1)c$ while the optimal shift $\mu^\star=(p-2)c/2$ gives $\rho_{\mu^\star I}=pc/\{2+(p-2)c\}<1$. In general, $\rho_{\mu I}\to1$ as $\mu\to\infty$, so the optimized shift always satisfies $\rho_{\mu^\star I}\le1$ and is admissible in Assumption~\ref{ass:A} as soon as $\Hl\succ0$.
\end{remark}

On subinterval $j$, let $\theta_\ell=\Theta(T_j+\ell\lambda)$. For a waveform $v$, we use the two discrete norms
\[
\norm{v}_j^2=\lambda\sum_{\ell=0}^{L-1}\bigl|\Hl^{-1/2}\cR\,v_\ell\bigr|^2,\qquad \tn{v}_j^2=\lambda\sum_{\ell=0}^{L-1}\bigl|\Hl^{1/2}v_\ell\bigr|^2, \qquad\text{so that}\qquad \norm{v}_j\le\rho_\Lambda\tn{v}_j .
\]
The first measures the coupling term and the second is an energy norm; they correspond to the interface norm and to the energy norm of the parabolic analysis of \citet{BuiJaphetMadayOmnes2022}. We write
\[
E_j^K=U_j^{(K)}-\Theta(T_j),\qquad e_j^{K,q}=w_j^{K,q}-\theta,\qquad \Gamma_\cG=\norm{(I-\tau H_n)^J}
\]
for the errors at the ends of the subintervals, the errors of the waveforms, and the norm of the linear part of the coarse propagator. The first main result states that the iteration converges for every number of sweeps.

\begin{theorem}\label{thm:A}
Under Assumption~\ref{ass:A}, for every $Q\ge1$ and every $0\le j\le M$,
\begin{equation}\label{eq:A}
\sum_{K=0}^\infty\E_\xi\bigl|U_j^{(K)}-\Theta(T_j)\bigr|^2 \le\sum_{i=0}^{j-1}\Gamma_Q^{\,i}R_{j-1-i},\qquad \Gamma_Q=8\Gamma_\cG^2+2Q,\quad R_j=\E_\xi|E_{j+1}^0|^2+2\,\E_\xi\norm{e_j^{0,0}}_j^2 .
\end{equation}
Consequently, $U_j^{(K)}\to\Theta(T_j)$ as $K\to\infty$, in conditional mean square and almost surely. If moreover $\rho_\Lambda<1$, then
\[
\sup_{0\le t\le T}\E_\xi\bigl|\Theta^{(K,M,Q)}(t)-\Theta(t)\bigr|^2\longrightarrow0 \qquad(K\to\infty).
\]
\end{theorem}

The coarse propagator is not required to be contractive, and $\Gamma_\cG\le1$ as soon as $\tau\norm{H_n}\le2$. The bound depends on the number of boosting steps, the learning rate and the batch size only through the initial errors $R_j$. The result is the analogue for boosting of the convergence theorem of \citet{BuiJaphetMadayOmnes2022} for parabolic equations, with $8\Gamma_\cG^2+2Q$ in place of the factor obtained there and with the random boosting path as the limit.

\subsection{Geometric convergence for general learners}\label{subsec:thmB}

The second result uses the properties of the fine and coarse propagators established by \citet{BuiParareal2026}. For a deterministic starting state $x$, the difference between one fine and one coarse propagation over subinterval $j$ splits into a centered part and a bias,
\[
\cF_j(x)-\cG(x)=\cZ_j(x)+\cB_j(x),\qquad \cZ_j(x)=\cF_j(x)-\E_\xi\cF_j(x),\qquad \cB_j(x)=\E_\xi\cF_j(x)-\cG(x).
\]
The propagators are assumed to satisfy the following conditions.

\begin{assumption}\label{ass:prop}
There are a constant $C\ge1$, independent of $n$, $M$, $L$, $J$ and $B$, and a nonnegative number $d_n$, which may depend on the discretization parameters, such that, conditionally on $\cD_n$:
\begin{enumerate}[label=(\roman*)]
\item the coarse propagator is continuously differentiable with $\sup_x\norm{D\cG(x)-I}\le C\Delta$;
\item for all $j$ and all deterministic $x,y$, $\E_\xi|\cZ_j(x)-\cZ_j(y)|^2\le C\Delta s_n^2|x-y|^2$, $\E_\xi|\cZ_j(x)|^2\le C\Delta s_n^2(1+|x|^2)$, $|\cB_j(x)-\cB_j(y)|\le C\Delta d_n|x-y|$ and $|\cB_j(x)|\le C\Delta d_n(1+|x|)$;
\item almost surely, $|\cF_{j,u}(x)-\cF_{j,u}(y)|\le C|x-y|$ for all $j$, $u\in[0,\Delta]$ and $x,y$;
\item $\E_\xi\max_{0\le j\le M}(1+|\Theta(T_j)|)^2\le C$.
\end{enumerate}
\end{assumption}

The centered part reflects the randomness of the learners over one subinterval, and $d_n$ bounds the bias of the coarse propagator relative to the mean of the fine one. For the coordinate learner, \citet[Theorem~3.11]{BuiParareal2026} shows that Assumption~\ref{ass:prop} holds with $d_n=\lambda+\tau$ on the events $\{\norm{H_n}+\norm{b_n}\le R\}$, with $C$ depending on $R$, $T$, $p$ and $\pi_{\min}$. For smooth learners $\widehat F(x,\xi)=f(x)+\sigma(x)\xi$ with bounded derivatives up to order two and bounded centered draws, it holds with $d_n=\lambda+\tau+s_n\sqrt\Delta$ \citep[Proposition~3.7]{BuiParareal2026}. The residual-fitting learner grows linearly in $x$, and it satisfies the same bounds on the events where $\norm{H_n}+\norm{b_n}$ is bounded, after modifying the learner outside a ball that contains all computed states \citep[Appendix~A.1]{BuiParareal2026}.

Let $\vartheta_j^K$ be the fine trajectory on subinterval $j$ started from $U_j^{(K)}$ with the stored draws, and let
\[
\varepsilon_0=\max_{0\le j<M}\ \max_{0\le\ell\le L}\Lx{w^{0,0}_{j,\ell}-\vartheta^0_{j,\ell}}
\]
be the error of the initial waveforms.

\begin{assumption}\label{ass:B}
Assumption~\ref{ass:prop} holds, the sweep has the form~\eqref{eq:sweep-general}, and one of the following two conditions holds.
\begin{enumerate}[label=(\alph*)]
\item The learner is the coordinate learner, with the sweep~\eqref{eq:sweep}, $\Hl\succ0$ and $\lambda(1+\nu)\norm{\Hl}\le1$. We set
\[
\kappa_\Lambda=\norm{\Hl^{-1/2}\cR},\qquad C_F=\kappa_\Lambda^2,\qquad c_d^2=(8\norm{\Hl}\Delta+32)\,\kappa_\Lambda^2\Delta .
\]
\item There are constants $L_1$ and $\nu\ge0$ with $\lambda(1+\nu)L_1\le1$ such that, for all boosting steps $m$ and deterministic $z,z',w,w'$,
\begin{align*}
\bigl|\E_\xi\Psi_m(z,w)-\E_\xi\Psi_m(z',w')\bigr|&\le L_1\bigl(|z-z'|+|w-w'|\bigr),\\
\E_\xi\bigl|\Psi_m(z,w)-\Psi_m(z',w')\bigr|^2&\le(1+\nu)L_1^2\bigl(|z-z'|+|w-w'|\bigr)^2 .
\end{align*}
We set $C_F=3L_1e^{5L_1\Delta}$ and $c_d^2=(4L_1^2\Delta+16L_1)\Delta$.
\end{enumerate}
\end{assumption}

Condition (b) is a Lipschitz condition in mean square on a single step of a sweep. It requires neither linearity, monotonicity, nor a shift.

\begin{proposition}\label{prop:learners}
Let the learner have the form $\widehat F(x,\xi)=\Phi(b_n-H_nx,\xi)$ of Section~\ref{subsec:boosting}, and write $\Phi(r,\bar\xi)$ for the average of $\Phi(r,\xi_r)$ over a batch of $B$ draws. Suppose that, for all $r,r'$, $|\E_\xi\Phi(r,\bar\xi)-\E_\xi\Phi(r',\bar\xi)|\le\ell_\Phi|r-r'|$ and $\E_\xi|\Phi(r,\bar\xi)-\Phi(r',\bar\xi)|^2\le(1+\nu)\ell_\Phi^2|r-r'|^2$. Then the sweep~\eqref{eq:sweep} satisfies condition~(b) with $L_1=\ell_\Phi\max\{\norm{\Hl},\norm{\cR}\}$. For the residual-fitting learner one can take $\ell_\Phi=1/a_2$ and $1+\nu=1+p/B$. For smooth learners with $\norm{D f}\le C_f$, $\norm{D\sigma}\le C_f$ and draws bounded by $L_\xi$, the blockwise sweep of Section~\ref{subsec:wr} satisfies condition~(b) with $L_1=\sqrt{\fb}\,C_f+\norm\Lambda$ and $1+\nu=(1+L_\xi/\sqrt B)^2$.
\end{proposition}

\begin{proof}
The residuals satisfy $|r-r'|\le\norm{\Hl}|z-z'|+\norm{\cR}|w-w'|$, which gives both inequalities. For the residual-fitting learner, $\varphi_c$ is Lipschitz with constant $(H_{n,cc}+a_2)^{-1}\le a_2^{-1}$, since its inverse has derivative $H_{n,cc}+a_2+3a_4\alpha^2$. The conditional mean of a single draw is $(\varphi_c(r_c)-\varphi_c(r'_c))_c$, of norm at most $a_2^{-1}|r-r'|$, and its second moment is $p\sum_c|\varphi_c(r_c)-\varphi_c(r'_c)|^2\le p\,a_2^{-2}|r-r'|^2$. Averaging $B$ independent draws adds at most $p\,a_2^{-2}|r-r'|^2/B$ to the squared mean. For smooth learners, block $i$ of $\Psi_m(z,w)-\Psi_m(z',w')$ is bounded by $\{C_f(1+|\bar\xi_m|)+\norm{\Lambda}\}(|z-z'|+|w-w'|)$, where $\bar\xi_m$ is the batch average of the draws, so its norm is at most $\{\sqrt{\fb}\,C_f(1+|\bar\xi_m|)+\norm\Lambda\}(|z-z'|+|w-w'|)$. The mean of $\bar\xi_m$ is zero and $\E_\xi|\bar\xi_m|^2\le L_\xi^2/B$, which gives both inequalities.
\end{proof}

Let $\tilde\eta_n=s_n+d_n$, which is at most $(1+\sqrt T)(s_n+\lambda+\tau)$ in all the cases above, and
\[
\sigma_q^2=\frac{(C_F\Delta)^q}{q!}\quad(q\ge0),\qquad \omega_Q=\sigma_Q^{1/2}.
\]
The quantity $\sigma_q$ bounds the contraction of $q$ sweeps on a subinterval of length $\Delta$. It decreases faster than any geometric sequence, which expresses the superlinear convergence of waveform relaxation on bounded time intervals. With this notation, the second main result gives geometric convergence in the number of iterations.

\begin{theorem}\label{thm:B}
Under Assumption~\ref{ass:B}, there is a constant $c\ge1$, depending only on $T$ and on the constant $C$ of Assumption~\ref{ass:prop}, such that, for every $Q\ge1$ and $K\ge0$,
\begin{align}
\Bigl(\E_\xi\max_{0\le j\le M}\bigl|U_j^{(K)}-\Theta(T_j)\bigr|^2\Bigr)^{1/2}
&\le\varrho_{n,Q}^{\,K}\,\bigl(c\,\tilde\eta_n+\omega_Q\varepsilon_0\bigr),\label{eq:B-end}\\
\Bigl(\E_\xi\|\Theta^{(K,M,Q)}-\Theta\|_\infty^2\Bigr)^{1/2}
&\le C_{**}\,\varrho_{n,Q}^{\,K}\,\bigl(c\,\tilde\eta_n+\omega_Q\varepsilon_0\bigr),\label{eq:B-path}
\end{align}
where
\[
\varrho_{n,Q}=c\,\tilde\eta_n+C_*\bigl(\omega_Q+\omega_Q^2\bigr),\qquad C_*=1+c(1+c\,\tilde\eta_n)+cM+c^2M,
\]
and $C_{**}=1+2c+2Mc_d\,\omega_Q\bigl(1+\sqrt{Q/(C_F\Delta)}\bigr)$. The constants do not depend on $L$, $J$, $B$, $K$ or $Q$, and $C_{**}$ is bounded in $Q$. In particular, let $Q_0$ be the smallest integer such that $\bar C_*(\omega_{Q_0}+\omega_{Q_0}^2)\le1/2$, where $\bar C_*=1+5c/4+cM+c^2M$. If $c\,\tilde\eta_n\le1/4$ and $Q\ge Q_0$, then $\varrho_{n,Q}\le3/4$, and the error decreases geometrically with the number of Parareal iterations.
\end{theorem}

\begin{remark}\label{rem:B}
Since $\sigma_Q$ decreases faster than geometrically, the threshold $Q_0$ is finite for every $C_F$ and $\Delta$, and it does not depend on the number $L=\Delta/\lambda$ of boosting steps per subinterval. As $Q\to\infty$, the factor per iteration tends to $c\,\tilde\eta_n$, the factor obtained by \citet{BuiParareal2026} when the fine propagators are computed exactly. For the coordinate learner, neither the positive definiteness of $H_n$ nor the condition $\rho_\Lambda\le1$ is needed. For $\Lambda=\mu I$ with $\mu>0$, one has $\kappa_\Lambda^2\le(\mu+\norm{H_n^{\rm off}})^2/\mu$, and the choice $\mu=\norm{H_n^{\rm off}}$ gives $C_F\le4\norm{H_n^{\rm off}}$, whatever the conditioning of $H_n$ and of its blocks. This is the role of the shift in this analysis. For general learners, the constant $C_F=3L_1e^{5L_1\Delta}$ comes from a Gronwall argument and is pessimistic unless $L_1\Delta\lesssim1$; for the coordinate learner, the dissipation due to $\Hl$ removes the exponential. The results hold for every fixed number $M$ of subintervals; the constants depend on $M$, and the value of $Q_0$ given by the proof is larger than the values that suffice in the experiments of Section~\ref{sec:numerical}. Finally, the initial waveform interpolates the coarse values at the ends of the subintervals. One fine or coarse propagation over a subinterval moves a state $x$ by at most $C(1+|x|)\Delta$, and the coarse values are bounded on the events where the data are bounded, so that $\varepsilon_0\le C\Delta$ there. The initial error $\varepsilon_0$ is thus bounded, without vanishing as $n\to\infty$, and it affects only the constant in~\eqref{eq:B-end} and~\eqref{eq:B-path}, not the rate.
\end{remark}

\subsection{Statistical consequences}\label{subsec:statistics}

We now relate the numerical error to the statistical behaviour of boosting. Let $\theta_n$ be the solution of $\dot x=f(x)$ with $\theta_n(0)=\beta_0$, which depends on the training data through $f$, and let $\theta$ be its population counterpart. \citet{BuiEsstafaJoint2026} establish, under conditions on the empirical fields and the learners, a joint functional limit
\begin{equation}\label{eq:jointlimit}
\Bigl(a_n(\theta_n-\theta),\ s_n^{-1}(\Theta-\theta_n)\Bigr)\Rightarrow(U,V) \qquad\text{in }C([0,T];\R^p)^2,
\end{equation}
with a sampling rate $a_n\to\infty$, typically $a_n=\sqrt n$, and independent continuous processes $U$ and $V$ that describe the sampling and learner fluctuations.

Early stopping selects a boosting time by validation. Let $R_{v,n}$ be an empirical validation loss, $I=[t_-,t_+]\subset(0,T)$ a search interval, $C_n(t)=R_{v,n}(\Theta(t))$ the validation criterion along the boosting path, and $\widehat t_n$ its smallest minimizer over $I$, with fitted value $\widehat\theta_n=\Theta(\widehat t_n)$. For the Parareal path, the same definitions give $C_n^{(K)}$, $\widehat t_n^{(K)}$ and $\widehat\theta_n^{(K)}=\Theta^{(K,M,Q)}(\widehat t_n^{(K)})$. When the population criterion $R_v(\theta(t))$ has a unique nondegenerate minimizer $t_\star$ in the interior of $I$, the selected time fluctuates around $t_\star$ at the scale $\bar h_n$, equal to $a_n^{-1}$ if $a_n^{3/2}s_n$ stays bounded and to $s_n^{2/3}$ otherwise \citep{BuiEsstafaJoint2026}. We use the following properties of the sequential selection; we also set $h_n=a_n^{-1}+s_n^{2/3}$, so that $h_n/\bar h_n$ converges to a finite limit and $h_n\ge\bar h_n$:
\begin{enumerate}[label=(V\arabic*)]
\item there are a closed ball $D_v$ whose interior contains $\theta(I)$ and random variables $L_{v,n}=O_\PP(1)$ such that $|R_{v,n}(x)-R_{v,n}(y)|\le L_{v,n}|x-y|$ for $x,y\in D_v$;
\item for every $b>0$, $\lim_{R\to\infty}\limsup_{n\to\infty}\PP\bigl(\inf\{C_n(t)-C_n(t_\star):t\in I,\ |t-t_\star|>R\bar h_n\}\le b\bar h_n^2\bigr)=0$, so that near-minimizers far from $t_\star$ are unlikely;
\item for every $A<\infty$, the local criterion $u\mapsto\bar h_n^{-2}\{C_n(t_\star+\bar h_nu)-C_n(t_\star)\}$ on $[-A,A]$ converges in law, jointly with $a_n(\theta_n-\theta)$, to a continuous process whose minimizer over $\R$ is almost surely unique.
\end{enumerate}
These are the conditions under which \citet[Theorem~5.5]{BuiParareal2026} identifies the limit laws of the selected time and fitted value; the limit process is a quadratic function plus a linear term and a two-sided Brownian motion.

\begin{corollary}\label{cor:C}
Suppose that Assumption~\ref{ass:B} holds on events whose probability tends to one, with constants independent of $n$, and that the mesh sizes satisfy $\lambda/\tau\to0$ and $\tau=O(s_n)$. Fix $Q\ge Q_0$. If the number of Parareal iterations satisfies
\[
K_n\ \ge\ \frac32\,\frac{\log(1/s_n)}{\log(4/3)},
\]
then $\|\Theta^{(K_n,M,Q)}-\Theta\|_\infty=O_\PP(s_n^{3/2})$, which is $o_\PP(s_n)$ and $o_\PP(h_n^2)$. Consequently:
\begin{enumerate}[label=(\roman*)]
\item if the boosting path satisfies the joint limit~\eqref{eq:jointlimit}, the same limit holds with $\Theta$ replaced by $\Theta^{(K_n,M,Q)}$;
\item under (V1)--(V3), $(\widehat t_n^{(K_n)}-\widehat t_n)/\bar h_n\to0$ and $|\widehat\theta_n^{(K_n)}-\widehat\theta_n|/\bar h_n\to0$ in probability, so that the selected time and fitted value of the coupled algorithm have the same limit laws as those of sequential boosting.
\end{enumerate}
More generally, (i) holds whenever $\|\Theta^{(K,M,Q)}-\Theta\|_\infty=o_\PP(s_n)$, and (ii) whenever it is $o_\PP(h_n^2)$.
\end{corollary}

\begin{proof}
Since $\tilde\eta_n\to0$, eventually $c\,\tilde\eta_n\le1/4$, and then $\varrho_{n,Q}\le3/4$ by Theorem~\ref{thm:B}, so that $\varrho_{n,Q}^{K_n}\le s_n^{3/2}$. The mesh conditions give $\lambda=(\lambda/\tau)(\tau/s_n)s_n=o(s_n)$, hence $\tilde\eta_n=O(s_n)$, and $\varepsilon_0=O_\PP(1)$ by Remark~\ref{rem:B}. By~\eqref{eq:B-path} and the conditional Markov inequality, the path error is $O_\PP(s_n^{3/2})$; since $h_n\ge s_n^{2/3}$, it is also $o_\PP(h_n^2)$. Statement~(i) follows from Slutsky's lemma. For~(ii), both paths lie in $D_v$ over $I$ with probability tending to one, and then (V1) gives $\sup_I|C_n^{(K_n)}-C_n|\le L_{v,n}\|\Theta^{(K_n,M,Q)}-\Theta\|_\infty=o_\PP(\bar h_n^2)$. Since $\widehat t_n^{(K_n)}$ minimizes $C_n^{(K_n)}$, we get $C_n(\widehat t_n^{(K_n)})-C_n(t_\star)\le2\sup_I|C_n^{(K_n)}-C_n|$, and (V2) shows that $(\widehat t_n^{(K_n)}-t_\star)/\bar h_n$ is tight; the same holds for $\widehat t_n$. The two local criteria differ by $o_\PP(1)$ uniformly on compact sets and converge jointly to the same limit by (V3), whose minimizer is unique; the argmin continuous mapping theorem \citep{KimPollard1990} gives $(\widehat t_n^{(K_n)}-\widehat t_n)/\bar h_n\to0$. Finally, the joint limit~\eqref{eq:jointlimit} implies that $\Theta$ is stochastically equicontinuous at the scale $\bar h_n$ around $t_\star$, and the path error is $o_\PP(\bar h_n)$, which gives the statement on the fitted values.
\end{proof}

With the fine propagators computed exactly, one Parareal iteration suffices for the same conclusions \citep{BuiParareal2026}. The price of the incomplete waveform relaxation is thus a logarithmic number of iterations. The factor $3/2$ and the base $4/3$ come from worst-case constants and are not sharp; in the experiments, a few iterations suffice.

\subsection{Proof of Theorem~\ref{thm:A}}\label{sec:proofA}

Throughout the proofs, $\cA_m$ denotes the sigma-field generated by $\cD_n$ and the draws of the first $m$ boosting steps, so that $\cH_j=\cA_{jL}$. We first check that the iterates are adapted to this filtration.

\begin{lemma}\label{lem:adapted}
For a sweep of the form~\eqref{eq:sweep-general} and all $K\ge0$, $0\le q\le Q$, $j$ and $\ell$, the value $U_j^{(K)}$ is $\cA_{jL}$-measurable and $w^{K,q}_{j,\ell}$ is $\cA_{jL+\ell}$-measurable.
\end{lemma}

\begin{proof}
The coarse prediction and the initial waveforms depend only on the training data. In \eqref{eq:sweep-general}, $z_{\ell+1}$ depends on $z_\ell$, $w_\ell$ and the draws of step $jL+\ell+1$, so a sweep maps an $\cA_{jL}$-measurable starting state and a waveform whose value at step $\ell$ is $\cA_{jL+\ell}$-measurable to a waveform with the same property. The update of the values at the ends of the subintervals uses $w^{k,Q}_{j,L}$, which is $\cA_{(j+1)L}$-measurable. Induction on $q$, $j$ and $K$ concludes.
\end{proof}

Although the waveform of the previous iteration was computed with the same draws, its value at step $\ell$ involves only the draws up to step $\ell$, and it is therefore independent of the draw used at the next step. This is what allows the energy argument to be averaged over the draws. The argument rests on the following energy inequality for one boosting step.

\begin{lemma}\label{lem:step}
Let the learner be the coordinate or full-gradient learner, with $\Hl\succ0$ and $\lambda(1+\nu)\norm{\Hl}\le1$. Fix $j$, let $x$ be $\cA_{jL}$-measurable and let $w$ be a waveform with $w_\ell$ $\cA_{jL+\ell}$-measurable, both square integrable, and let $z=\cS_j(x,w)$. Let $\theta^\circ$ be the fine trajectory on subinterval $j$ started from an $\cA_{jL}$-measurable state, and set $e_\ell=z_\ell-\theta^\circ_\ell$ and $\delta_\ell=w_\ell-\theta^\circ_\ell$. Then, for $0\le\ell<L$,
\[
\E\bigl[|e_{\ell+1}|^2\mid\cA_{jL+\ell}\bigr]+\lambda\bigl|\Hl^{1/2}e_\ell\bigr|^2 \le|e_\ell|^2+\lambda\bigl|\Hl^{-1/2}\cR\,\delta_\ell\bigr|^2 .
\]
\end{lemma}

\begin{proof}
Write $\widehat D=\widehat D_{jL+\ell+1}$. The reference satisfies $\theta^\circ_{\ell+1}=\theta^\circ_\ell+\lambda\widehat D(b_n-\Hl\theta^\circ_\ell+\cR\theta^\circ_\ell)$, so that
\[
e_{\ell+1}=e_\ell-\lambda\widehat D\,u_\ell,\qquad u_\ell=\Hl e_\ell-\cR\delta_\ell=\Hl^{1/2}(y_\ell-\psi_\ell),\quad y_\ell=\Hl^{1/2}e_\ell,\ \ \psi_\ell=\Hl^{-1/2}\cR\delta_\ell .
\]
By Lemma~\ref{lem:adapted}, $e_\ell$ and $u_\ell$ are $\cA_{jL+\ell}$-measurable, while $\widehat D$ is independent of $\cA_{jL+\ell}$ with $\E\widehat D=I$ and, for a fixed vector $u$, $\E|(\widehat D-I)u|^2=B^{-1}\sum_c(\pi_c^{-1}-1)u_c^2\le\nu|u|^2$. Hence
\[
\E\bigl[|e_{\ell+1}|^2\mid\cA_{jL+\ell}\bigr] \le|e_\ell|^2-2\lambda\langle e_\ell,u_\ell\rangle+\lambda^2(1+\nu)|u_\ell|^2 .
\]
Now $\langle e_\ell,u_\ell\rangle=|y_\ell|^2-\langle y_\ell,\psi_\ell\rangle$ and $\lambda(1+\nu)|u_\ell|^2\le\lambda(1+\nu)\norm{\Hl}\,|y_\ell-\psi_\ell|^2\le|y_\ell-\psi_\ell|^2$. The right-hand side is therefore at most $|e_\ell|^2-2\lambda|y_\ell|^2+2\lambda\langle y_\ell,\psi_\ell\rangle+\lambda|y_\ell-\psi_\ell|^2 =|e_\ell|^2-\lambda|y_\ell|^2+\lambda|\psi_\ell|^2$.
\end{proof}

Summing this inequality over the steps of a subinterval gives an energy inequality for a whole sweep.

\begin{lemma}\label{lem:energy}
Under the conditions of Lemma~\ref{lem:step}, let $w^{(q)}=\cS_j(x,w^{(q-1)})$, with errors $e^q=w^{(q)}-\theta^\circ$ and $e_0=x-\theta^\circ_0$. Then, for every $q\ge1$ and $\ell\le L$,
\begin{equation}\label{eq:sweep-energy}
\E_\xi|e^q_\ell|^2\le\E_\xi|e_0|^2+\E_\xi\norm{e^{q-1}}_j^2,\qquad \E_\xi|e^q_L|^2+\E_\xi\tn{e^q}_j^2\le\E_\xi|e_0|^2+\E_\xi\norm{e^{q-1}}_j^2 .
\end{equation}
If moreover $\rho_\Lambda\le1$, then for every $Q\ge1$
\begin{equation}\label{eq:energy}
\sum_{q=1}^Q\Bigl\{\E_\xi|e^q_L|^2+(1-\rho_\Lambda^2)\,\E_\xi\tn{e^q}_j^2\Bigr\} +\E_\xi\norm{e^Q}_j^2\le Q\,\E_\xi|e_0|^2+\E_\xi\norm{e^0}_j^2 .
\end{equation}
\end{lemma}

\begin{proof}
Taking expectations in Lemma~\ref{lem:step} and summing over the boosting steps gives~\eqref{eq:sweep-energy}. Since $\norm{e^q}_j^2\le\rho_\Lambda^2\tn{e^q}_j^2$, the second inequality in~\eqref{eq:sweep-energy} implies $\E_\xi|e^q_L|^2+(1-\rho_\Lambda^2)\E_\xi\tn{e^q}_j^2+\E_\xi\norm{e^q}_j^2\le\E_\xi|e_0|^2 +\E_\xi\norm{e^{q-1}}_j^2$. Summing over $q$, the terms $\E_\xi\norm{e^q}_j^2$ cancel except the first and the last.
\end{proof}

\begin{proof}[Proof of Theorem~\ref{thm:A}]
\emph{Step 1: energy over the Parareal iterations.} On subinterval $j$ at iteration $K$, the sweeps start from $U_j^{(K)}$, which is $\cA_{jL}$-measurable, and from the waveform $w_j^{K,0}$, which is adapted by Lemma~\ref{lem:adapted}. Inequality~\eqref{eq:energy} with $\theta^\circ=\theta$ and $e_0=E_j^K$ gives
\[
\sum_{q=1}^Q\Bigl\{\E_\xi|e^{K,q}_{j,L}|^2+(1-\rho_\Lambda^2)\E_\xi\tn{e^{K,q}_j}_j^2\Bigr\} +\E_\xi\norm{e_j^{K,Q}}_j^2\le Q\,\E_\xi|E_j^K|^2+\E_\xi\norm{e_j^{K,0}}_j^2 .
\]
Since each iteration starts from the last waveform of the previous one, $e_j^{K+1,0}=e_j^{K,Q}$, and summing over $K=0,\dots,\bar K$ cancels the coupling terms:
\begin{equation}\label{eq:step1}
\sum_{K=0}^{\bar K}\sum_{q=1}^Q\Bigl\{\E_\xi|e^{K,q}_{j,L}|^2+(1-\rho_\Lambda^2)\E_\xi\tn{e_j^{K,q}}_j^2\Bigr\} \le Q\sum_{K=0}^{\bar K}\E_\xi|E_j^K|^2+\E_\xi\norm{e_j^{0,0}}_j^2 .
\end{equation}

\emph{Step 2: the coarse update.} The coarse propagator is affine with linear part $\widetilde G=(I-\tau H_n)^J$, and $\Theta(T_{j+1})=\theta_L$. The update in Algorithm~\ref{alg:pwr} gives, pathwise,
\[
E_{j+1}^{K+1}=e^{K,Q}_{j,L}+\widetilde G\bigl(E_j^{K+1}-E_j^K\bigr),\qquad E_0^K=0 .
\]
Hence $|E_{j+1}^{K+1}|^2\le4\Gamma_\cG^2(|E_j^{K+1}|^2+|E_j^K|^2)+2|e^{K,Q}_{j,L}|^2$, and
\[
\sum_{K=0}^{\bar K}\E_\xi|E_{j+1}^{K+1}|^2\le8\Gamma_\cG^2\sum_{K=0}^{\bar K+1}\E_\xi|E_j^K|^2 +2\sum_{K=0}^{\bar K}\E_\xi|e^{K,Q}_{j,L}|^2 .
\]

\emph{Step 3: induction over the subintervals.} Combining with~\eqref{eq:step1} and adding $\E_\xi|E_{j+1}^0|^2$ gives
\[
\sum_{K=0}^{\bar K+1}\E_\xi|E_{j+1}^K|^2\le\Gamma_Q\sum_{K=0}^{\bar K+1}\E_\xi|E_j^K|^2+R_j .
\]
Induction on $j$ from $E_0^K=0$ gives~\eqref{eq:A} uniformly in $\bar K$. The series converges, which implies convergence in conditional mean square and, since $\E_\xi\sum_K|E_j^K|^2<\infty$, almost sure convergence.

\emph{Step 4: the path.} If $\rho_\Lambda<1$, \eqref{eq:step1} and~\eqref{eq:A} give $\sum_K\E_\xi\tn{e_j^{K,q}}_j^2<\infty$, hence $\E_\xi\norm{e_j^{K,q}}_j^2\to0$ for $1\le q\le Q$. By the first inequality in~\eqref{eq:sweep-energy}, $\max_\ell\E_\xi|e^{K,Q}_{j,\ell}|^2\le\E_\xi|E_j^K|^2+\E_\xi\norm{e_j^{K,Q-1}}_j^2\to0$, where $e_j^{K,0}=e_j^{K-1,Q}$ when $Q=1$. At a grid time, the error of the returned path equals $e^{K,Q}_{j,\ell}+(\ell/L)(E_{j+1}^K-e^{K,Q}_{j,L})$. Both paths are piecewise linear on the fine grid, so the error at any time is a convex combination of errors at grid times, and the convergence extends to all $t$.
\end{proof}

\begin{remark}
For $\rho_\Lambda=1$ the values at the ends of the subintervals still converge; the strict inequality is only used for the waveforms. The proof uses the learner only through $\E\widehat D=I$, the bound on $\E|(\widehat D-I)u|^2$ and the fact that $\widehat D$ is diagonal, so it extends to any linear learner of the residual with these properties. For nonlinear learners, the energy argument would require a monotonicity property of the block update in place of $\Hl\succ0$, and convergence is established here only for $Q\ge Q_0$, by Theorem~\ref{thm:B}.
\end{remark}

\subsection{Proof of Theorem~\ref{thm:B}}\label{sec:proofB}

Lemma~\ref{lem:adapted} holds in both cases of Assumption~\ref{ass:B}. Let $\chi_j^{K,q}=w_j^{K,q}-\vartheta_j^K$ be the difference between the waveform and the fine trajectory from the current starting value, which vanishes at $\ell=0$, and let
\[
\ee_K=\Lx{\max_{0\le j\le M}|E_j^K|},\qquad \ww_K=\max_{0\le j<M}\ \max_{0\le\ell\le L}\Lx{\chi^{K,0}_{j,\ell}},\qquad \ww_0=\varepsilon_0 .
\]
The errors of the sweeps then satisfy a superlinear bound.

\begin{lemma}\label{lem:volterra}
Under Assumption~\ref{ass:B}, for all $K$, $j$ and $q\ge1$,
\[
\max_{0\le\ell\le L}\Lx{\chi^{K,q}_{j,\ell}}\le\sigma_q\,\ww_K,\qquad \Lx{\max_{0\le\ell\le L}|\chi^{K,q}_{j,\ell}|}\le c_d\,(\sigma_q+\sigma_{q-1})\,\ww_K .
\]
\end{lemma}

\begin{proof}
Fix $K$ and $j$, write $\chi=\chi_j^{K,q}$, $\chi'=\chi_j^{K,q-1}$, $\vartheta=\vartheta_j^K$ and $m_q(\ell)=\E_\xi|\chi^{K,q}_{j,\ell}|^2$. All are adapted, and the draws of the next boosting step are independent of the past.

\emph{Case (a).} Lemma~\ref{lem:step} with reference $\theta^\circ=\vartheta$ applies; its proof does not use the condition $H_n\preceq2\Hl$. Since $\chi_0=0$, summation gives
\begin{equation}\label{eq:volt-a}
m_q(\ell)+\lambda\sum_{k<\ell}\E_\xi|\Hl^{1/2}\chi_k|^2 \le\lambda\sum_{k<\ell}\E_\xi|\Hl^{-1/2}\cR\chi'_k|^2\le\kappa_\Lambda^2\,\lambda\sum_{k<\ell}m_{q-1}(k).
\end{equation}

\emph{Case (b).} Here $\chi_{\ell+1}=\chi_\ell+\lambda\Upsilon_\ell$ with $\Upsilon_\ell=\Psi(\vartheta_\ell+\chi_\ell,\vartheta_\ell+\chi'_\ell)-\Psi(\vartheta_\ell,\vartheta_\ell)$. Let $\bar\mu_\ell=\E[\Upsilon_\ell\mid\cA_{jL+\ell}]$. The arguments of $\Psi$ are $\cA_{jL+\ell}$-measurable, while the draws of step $jL+\ell+1$ are independent of $\cA_{jL+\ell}$ conditionally on $\cD_n$. The conditional moments of $\Upsilon_\ell$ are therefore those of condition~(b) evaluated at the current arguments, so that $|\bar\mu_\ell|\le L_1(|\chi_\ell|+|\chi'_\ell|)$ and $\E[|\Upsilon_\ell|^2\mid\cA_{jL+\ell}]\le(1+\nu)L_1^2(|\chi_\ell|+|\chi'_\ell|)^2$. Hence, using $\lambda(1+\nu)L_1\le1$,
\[
\E\bigl[|\chi_{\ell+1}|^2\mid\cA_{jL+\ell}\bigr] \le|\chi_\ell|^2+2\lambda L_1|\chi_\ell|(|\chi_\ell|+|\chi'_\ell|)+2\lambda L_1(|\chi_\ell|^2+|\chi'_\ell|^2) \le(1+5\lambda L_1)|\chi_\ell|^2+3\lambda L_1|\chi'_\ell|^2 ,
\]
and the discrete Gronwall inequality gives $m_q(\ell)\le3L_1e^{5L_1\Delta}\lambda\sum_{k<\ell}m_{q-1}(k)$.

In both cases $m_q(\ell)\le C_F\lambda\sum_{k<\ell}m_{q-1}(k)$ and $m_0(k)\le\ww_K^2$. Since $\lambda\sum_{k<\ell}(k\lambda)^{q-1}/(q-1)!\le(\ell\lambda)^q/q!$, induction on $q$ gives $m_q(\ell)\le(C_F\ell\lambda)^q/q!\cdot\ww_K^2\le\sigma_q^2\ww_K^2$, which is the first bound.

For the second bound, write $\chi_\ell=\lambda\sum_{k<\ell}\bar\mu_k+\mathcal M_\ell$, where $\mathcal M$ is a martingale. In case~(b), the drift satisfies $\max_\ell|\lambda\sum_{k<\ell}\bar\mu_k|^2\le\Delta\lambda\sum_k|\bar\mu_k|^2 \le2L_1^2\Delta\lambda\sum_k(|\chi_k|^2+|\chi'_k|^2)$, and Doob's inequality gives $\E_\xi\max_\ell|\mathcal M_\ell|^2\le4\lambda^2\sum_k\E_\xi|\Upsilon_k|^2\le8L_1\lambda\sum_k\E_\xi(|\chi_k|^2+|\chi'_k|^2)$. Since $\lambda\sum_k(m_q(k)+m_{q-1}(k))\le\Delta(\sigma_q^2+\sigma_{q-1}^2)\ww_K^2$, this gives $\E_\xi\max_\ell|\chi_\ell|^2\le(4L_1^2\Delta+16L_1)\Delta(\sigma_q^2+\sigma_{q-1}^2)\ww_K^2$. In case~(a), $\bar\mu_k=-u_k$ with $u_k=\Hl\chi_k-\cR\chi'_k$, and~\eqref{eq:volt-a} gives $\lambda\sum_k\E_\xi|u_k|^2\le4\norm{\Hl}\kappa_\Lambda^2\Delta\,\sigma_{q-1}^2\ww_K^2$. The same two steps, with $\E|(\widehat D-I)u|^2\le\nu|u|^2$ and $\lambda\nu\norm{\Hl}\le1$, give $\E_\xi\max_\ell|\chi_\ell|^2\le(8\norm{\Hl}\Delta+32)\kappa_\Lambda^2\Delta\,\sigma_{q-1}^2\ww_K^2$.
\end{proof}

The next lemma is the discrete Gronwall inequality with martingale forcing used by \citet{BuiParareal2026}; we state the form needed here, with an additional forcing term.

\begin{lemma}\label{lem:gronwall}
Let Assumption~\ref{ass:prop}(i) hold. Let $u_j$, $0\le j\le M$, and $v_j$, $0\le j<M$, be $\cH_j$-measurable with $u_0=0$, and suppose that
\[
u_{j+1}=\cG(v_j+u_j)-\cG(v_j)+z_j+b_j+g_j,
\]
where $z_j$ and $b_j$ are $\cH_{j+1}$-measurable, $\E(z_j\mid\cH_j)=0$, $\E(|z_j|^2\mid\cH_j)\le C\Delta s_n^2a_j^2$ and $|b_j|\le C\Delta d_na_j$ for some $\cH_j$-measurable $a_j\ge0$, and $g_j$ is arbitrary. Then
\[
\Lx{\max_{0\le j\le M}|u_j|}\le e^{CT}\Bigl\{(2\sqrt{CT}\,s_n+CTd_n) \Lx{\max_{j<M}a_j}+\sum_{j<M}\Lx{g_j}\Bigr\}.
\]
\end{lemma}

\begin{proof}
By the mean value theorem, $\cG(v_j+u_j)-\cG(v_j)=W_ju_j$ with $\norm{W_j-I}\le C\Delta$. Summing the recursion gives $u_i=\sum_{j<i}(W_j-I)u_j+\sum_{j<i}(b_j+g_j)+\sum_{j<i}z_j$. With $\Xi=\max_{i\le M}|\sum_{j<i}z_j|$ and $\bar a=\max_ja_j$, and since $M\Delta=T$,
\[
|u_i|\le C\Delta\sum_{j<i}|u_j|+CTd_n\bar a+\sum_{j<M}|g_j|+\Xi,
\]
and the discrete Gronwall inequality gives $\max_i|u_i|\le e^{CT}(CTd_n\bar a+\sum_j|g_j|+\Xi)$. This bound is pathwise and uses no property of the forcing terms. The partial sums of the $z_j$ form a martingale for the sigma-fields $\cH_i$, so Doob's inequality gives $\E_\xi\Xi^2\le4\sum_j\E_\xi|z_j|^2\le4CTs_n^2\E_\xi\bar a^2$. Taking conditional $L^2$ norms concludes.
\end{proof}

The errors at the ends of the subintervals and the errors of the waveforms satisfy a coupled recursion.

\begin{lemma}\label{lem:coupled}
With $c_1=e^{CT}\max\{2\sqrt{CT}+CT,\,1\}$,
\begin{align}
\ee_{K+1}&\le c_1\tilde\eta_n\,\ee_K+c_1M\sigma_Q\,\ww_K,\label{eq:rec-A}\\
\ww_{K+1}&\le\sigma_Q\,\ww_K+C\,(\ee_K+\ee_{K+1}).\label{eq:rec-B}
\end{align}
\end{lemma}

\begin{proof}
\emph{Values at the ends of the subintervals.} The last waveform satisfies $w^{K,Q}_{j,L}=\cF_j(U_j^{(K)})+r_j^K$ with $r_j^K=\chi^{K,Q}_{j,L}$. With $V_j=\Theta(T_j)$, so that $V_{j+1}=\cF_j(V_j)=\cG(V_j)+\cZ_j(V_j)+\cB_j(V_j)$, the update of Algorithm~\ref{alg:pwr} gives
\[
E_{j+1}^{K+1}=\cG(V_j+E_j^{K+1})-\cG(V_j)+z_j+b_j+r_j^K,
\]
with $z_j=\cZ_j(V_j+E_j^K)-\cZ_j(V_j)$ and $b_j=\cB_j(V_j+E_j^K)-\cB_j(V_j)$. Without $r_j^K$, this is the error recursion of Parareal with exact fine propagators. By Lemma~\ref{lem:adapted}, $V_j$ and $E_j^K$ are $\cH_j$-measurable, and the draws of subinterval $j$ are independent of $\cH_j$, so Assumption~\ref{ass:prop}(ii) shows that $z_j$ is conditionally centered with conditional second moment at most $C\Delta s_n^2|E_j^K|^2$, and that $|b_j|\le C\Delta d_n|E_j^K|$. Lemma~\ref{lem:gronwall} with $a_j=|E_j^K|$ and $g_j=r_j^K$, together with $\Lx{r_j^K}\le\sigma_Q\ww_K$ from Lemma~\ref{lem:volterra}, proves~\eqref{eq:rec-A}.

\emph{Waveforms.} Since each iteration starts from the last waveform of the previous one, $\chi_j^{K+1,0}=w_j^{K,Q}-\vartheta_j^{K+1}=\chi_j^{K,Q}+(\vartheta_j^K-\vartheta_j^{K+1})$. The first term is bounded by Lemma~\ref{lem:volterra}. By Assumption~\ref{ass:prop}(iii), $|\vartheta^K_{j,\ell}-\vartheta^{K+1}_{j,\ell}|\le C|E_j^K-E_j^{K+1}|$, which gives~\eqref{eq:rec-B}.
\end{proof}

\begin{proof}[Proof of Theorem~\ref{thm:B}]
Take $c\ge\max\{c_1,C\}$ and let $\cN_K=\max\{\ee_K,\omega_Q\ww_K\}$. Since $\sigma_Q\ww_K=\omega_Q\cdot\omega_Q\ww_K\le\omega_Q\cN_K$, \eqref{eq:rec-A} gives $\ee_{K+1}\le(c\tilde\eta_n+cM\omega_Q)\cN_K$, and~\eqref{eq:rec-B} gives
\[
\omega_Q\ww_{K+1}\le\omega_Q^2\cN_K+c\,\omega_Q\bigl(1+c\tilde\eta_n+cM\omega_Q\bigr)\cN_K .
\]
Both factors are at most $\varrho_{n,Q}$, so $\cN_{K+1}\le\varrho_{n,Q}\cN_K$ and $\ee_K\le\varrho_{n,Q}^K\max\{\ee_0,\omega_Q\varepsilon_0\}$. For the coarse prediction, $V_{j+1}=\cG(V_j)+\cZ_j(V_j)+\cB_j(V_j)$ gives $E_{j+1}^0=\cG(V_j+E_j^0)-\cG(V_j)-\cZ_j(V_j)-\cB_j(V_j)$, and Lemma~\ref{lem:gronwall} with $a_j=1+|V_j|$, $g_j=0$ and Assumption~\ref{ass:prop}(iv) gives $\ee_0\le c\,\tilde\eta_n$ after enlarging $c$. This proves~\eqref{eq:B-end}.

For the path, on subinterval $j$ and at a grid time, the error of the returned path equals
\[
\chi^{K,Q}_{j,\ell}+\bigl(\vartheta^K_{j,\ell}-\theta_\ell\bigr) +\frac{\ell}{L}\Bigl\{E_{j+1}^K-\bigl(\vartheta^K_{j,L}-\theta_L\bigr)-\chi^{K,Q}_{j,L}\Bigr\},
\]
with $|\vartheta^K_{j,\ell}-\theta_\ell|\le C|E_j^K|$, and both paths are piecewise linear. By Lemma~\ref{lem:volterra},
\[
\Lx{\|\Theta^{(K,M,Q)}-\Theta\|_\infty}\le(1+2C)\,\ee_K+2Mc_d(\sigma_Q+\sigma_{Q-1})\,\ww_K .
\]
Since $\sigma_{Q-1}=\sigma_Q\sqrt{Q/(C_F\Delta)}$ and $\sigma_Q\ww_K\le\omega_Q\cN_K$, this gives~\eqref{eq:B-path}.
\end{proof}

The factor $\tilde\eta_n$ in Theorem~\ref{thm:B} comes from the martingale structure of the difference between fine and coarse propagators, which the incomplete relaxation does not affect; the incompleteness enters only through the terms $r_j^K$, which are not centered. For the coordinate learner with $\rho_\Lambda<1$, the energy inequality~\eqref{eq:sweep-energy} gives an analogous bound with $\rho_\Lambda^{(Q-1)/2}$ in place of $\omega_Q$, which is better for long subintervals and well-conditioned blocks.

\section{Numerical experiments}\label{sec:numerical}

\subsection{Cost model}\label{sec:cost}

As in \citet{BuiJaphetMadayOmnes2022}, the reference method is pure block waveform relaxation over $[0,T]$, without Parareal. Let $S_J$ be the number of full-interval sweeps it needs to reach a prescribed tolerance, and let $S_P$ be the sum, over the Parareal iterations $0,\dots,K$, of the largest number of sweeps performed on any subinterval. Thus $S_P=(K+1)Q$ for fixed $Q$, while for a fine solver iterated to convergence the count varies between subintervals and iterations. The last iteration is included because it produces the returned path.

Let $c_F$ be the cost of one fine step of a sweep and $c_G$ the cost of one coarse Euler step, and set $r=c_G/c_F$. Both methods are started from the coarse solver: pure relaxation from the coarse Euler trajectory with $J_0=MJ$ steps on $[0,T]$, and the coupled method from its coarse prediction. With the $M$ subintervals processed simultaneously and the coarse values of the previous iteration cached, the ideal costs, excluding communication, are
\[
T_J=J_0c_G+S_JNc_F,\qquad T_{P}=(K+1)MJc_G+S_PLc_F,
\]
and the ideal gain is
\begin{equation}\label{eq:gain}
G(r)=\frac{S_JN+rJ_0}{S_PN/M+r(K+1)MJ},\qquad G^0=G(0)=\frac{M\,S_J}{S_P}.
\end{equation}
The coarse work in $T_P$ is sequential, so it limits the gain for large $M$ or $K$. If, in addition, each of the $\fb$ blocks runs on its own processor, $c_F$ is replaced by the cost of one block step plus the assembly of the coupling terms. No such factor is included in the gains reported below.

\subsection{Synthetic designs}\label{subsec:design}

We use the two learners of Section~\ref{subsec:boosting} on equicorrelated designs, in which all features are correlated and the blocks are therefore coupled. The training covariates are Gaussian, $X_i\sim N(0,\Sigma)$ with $\Sigma=(1-c)I+c\mathbf 1\mathbf 1^\top$, and the response is $Y_i=1.6\,X_i^\top\beta+\varepsilon_i$, where $\beta$ repeats the pattern $(1,-0.8,0.6,0.4)$ and the errors are standard Gaussian. The validation observations are independent and follow the same model with coefficient $\beta$ instead of $1.6\beta$, as in the experiments of \citet{BuiParareal2026}, and the validation loss is $R_{v,n}(x)=\frac12x^\top H_{v,n}x-b_{v,n}^\top x$, computed from the validation sample. We consider three designs:
\begin{itemize}
\item strong coupling, with $p=16$ features, $c=0.8$, and $\fb=8$ blocks of two features;
\item moderate coupling, with $p=16$, $c=0.5$, and $\fb=4$ blocks of four features;
\item many features, with $p=64$, $c=0.8$, and $\fb=8$ blocks of eight features.
\end{itemize}

The training and validation samples both have size $n=1764$, the largest size considered by \citet{BuiParareal2026}. We take $T=4$, $B=1$, uniform coordinate draws and $\beta_0=0$. The number of boosting steps is $N\approx4n^{3/2}$, rounded to a multiple of every value of $M$, which gives $N=296\,352$, $\lambda=T/N$ and $s_n=\sqrt\lambda=3.67\times10^{-3}$. Each subinterval contains $J=\mathrm{round}(\Delta/s_n)$ coarse steps, that is $J=181$ for $M=6$ and $J=91$ for $M=12$. The residual-fitting learner uses $a_2=0.25$ and $a_4=0.5$. The shift is $\Lambda=\mu I$, where $\mu$ minimizes $\rho_{\mu I}$ for the observed Gram matrix; we compute it once per data set by a golden-section search on $[0,2\norm{H_n^{\rm off}}]$, and all methods use the same value. For the strongly coupled design and the first replication, the optimized shift is $\mu^\star=4.61$, with $\rho_{\mu^\star I}=0.972$ against $\rho_0=6.19$ without shift. For the moderately coupled design, $\mu^\star=1.88$ and $\rho_{\mu^\star I}=0.891$ against $\rho_0=2.37$. For $p=64$, the medians over the replications are $\mu^\star=19.5$, $\rho_{\mu^\star I}=0.994$ and $\rho_0=6.79$.

The target is the sequential boosting path $\Theta$ computed with the same data and draws. With $\delta_n=n^{-1/2}+s_n$ and $h_n=n^{-1/2}+s_n^{2/3}$, which are the scales of the path fluctuations and of the validation criterion near its minimum, a method stops at the first iterate $\widehat\Theta$ that meets the \emph{statistical tolerance}
\[
\norm{\widehat\Theta-\Theta}_\infty\le0.1\,\delta_n,\qquad \sup_{0.4\le t\le3.6}\bigl|R_{v,n}(\widehat\Theta(t))-R_{v,n}(\Theta(t))\bigr|\le0.1\,h_n^2,
\]
as in the experiments of \citet{BuiParareal2026}. We also report the \emph{strict tolerance} $\norm{\widehat\Theta-\Theta}_\infty\le10^{-6}\max_t|\Theta(t)|$, which measures convergence to the sequential path itself. We compare three methods:
\begin{itemize}
\item pure block waveform relaxation on $[0,T]$, started from the coarse Euler trajectory with $J_0=MJ$ steps, interpolated on the fine grid, whose number of sweeps is $S_J$;
\item Algorithm~\ref{alg:pwr} with $Q\in\{2,4,8\}$ sweeps per Parareal iteration;
\item Algorithm~\ref{alg:pwr} with the relaxation iterated on each subinterval until the waveform changes by less than $10^{-12}\max_t|\Theta(t)|$, which we denote by $Q=\infty$.
\end{itemize}
Pure relaxation thus starts from a better trajectory than the coupled method, at the same coarse cost. We use $M\in\{6,12\}$, at most $60$ Parareal iterations, and $20$ independent replications, or $10$ for $p=64$, and the tables report medians.

\paragraph{Benchmarking and practical stopping} The tolerances above use the sequential path
$\Theta$, which we compute only to evaluate the methods. All sweep and iteration counts reported below, including those used in the timings of Sections~\ref{subsec:timing} and~\ref{subsec:distributed}, are the smallest counts that attain a verified accuracy. This measures the cost of reaching a given accuracy, but it is not a stopping rule, since $\Theta$ is unknown in practice. A user can choose the number of Parareal iterations in two ways.

The first is the fixed number given by Corollary~\ref{cor:C}, $K_n\ge\frac32\log(1/s_n)/\log(4/3)$, which only depends on the learning rate and the batch size; it gives $K_n=30$ for $n=1764$ and $K_n=34$ for $n=5000$. This guarantee requires $Q\ge Q_0$, and the threshold $Q_0$ is not known in practice. In our experiments with $Q\ge4$ at the statistical tolerance, at most $12$ iterations were needed for $p=16$ and $19$ on the real data, but up to $36$ for $p=64$ with $Q=4$, which exceeds $K_n$ and is consistent with $Q=4$ being below the threshold for that design.

The second is a heuristic based on successive iterates: stop at the first $K$ such that
\[
\bigl\|\Theta^{(K,M,Q)}-\Theta^{(K-1,M,Q)}\bigr\|_\infty\le\epsilon\,\delta_n \quad\text{and}\quad \sup_{t\in I}\bigl|R_{v,n}(\Theta^{(K,M,Q)}(t))-R_{v,n}(\Theta^{(K-1,M,Q)}(t))\bigr|\le\epsilon\,h_n^2,
\]
with a safety factor $\epsilon$. Both quantities are computable: each worker evaluates them on its subinterval, and one reduction over the workers per iteration gives the maxima. If the error decreased geometrically with factor $\varrho<1$, it would be at most $\varrho/(1-\varrho)$ times the successive difference, that is at most three times for $\varrho\le3/4$, which suggests $\epsilon\le0.03$ for the statistical tolerance used here. Theorem~\ref{thm:B} only controls mean-square errors and requires $Q\ge Q_0$, and the error may first grow, as observed for $Q=2$, so this rule is a heuristic without a guarantee; we have not evaluated it in our experiments.

\subsection{Results on synthetic designs}\label{subsec:results}

\begin{table}[t]
\caption{Strong coupling ($p=16$, $c=0.8$, $\fb=8$). Median sweep counts and ideal gains relative to pure block waveform relaxation. $S_J$: sweeps of pure relaxation; $K$ and $K_{\max}$: median and maximal number of Parareal iterations; $S_P$: total sweeps of the coupled method; $G^0$ and $G(16)$: gains~\eqref{eq:gain} without and with coarse cost, $r=16$.}
\label{tab:c08}
\centering
\begin{tabular}{@{}llrrrrrrrrrr@{}}
\toprule
& & \multicolumn{6}{c}{statistical tolerance} & \multicolumn{4}{c}{strict tolerance}\\
\cmidrule(lr){3-8}\cmidrule(lr){9-12}
$M$ & $Q$ & $S_J$ & $K$ & $K_{\max}$ & $S_{P}$ & $G^0$ & $G(16)$ & $S_J$ & $K$ & $S_{P}$ & $G^0$\\
\midrule
\multicolumn{12}{@{}l}{\emph{Coordinate learner}}\\
6 & 2 & 37 & 18 & 20 & 38 & 5.8 & 5.0 & 48 & 28 & 58 & 5.0\\
& 4 & 37 & 10 & 11 & 44 & 5.0 & 4.6 & 48 & 16 & 68 & 4.2\\
& 8 & 37 & 6 & 6 & 56 & 4.0 & 3.8 & 48 & 9 & 80 & 3.6\\
& $\infty$ & 37 & 1 & 1 & 51 & 4.4 & 4.3 & 48 & 2 & 73 & 3.9\\
12 & 2 & 37 & 17 & 18 & 36 & 12.3 & 9.1 & 48 & 31 & 64 & 9.0\\
& 4 & 37 & 10 & 12 & 44 & 10.1 & 8.6 & 48 & 17 & 72 & 8.0\\
& 8 & 37 & 2 & 2 & 24 & 18.5 & 17.0 & 48 & 5 & 48 & 12.0\\
& $\infty$ & 37 & 1 & 2 & 39 & 11.4 & 11.0 & 48 & 2 & 55 & 10.5\\
\midrule
\multicolumn{12}{@{}l}{\emph{Residual-fitting learner}}\\
6 & 2 & 28 & 15 & 15 & 32 & 5.2 & 4.5 & 39 & 23 & 48 & 4.9\\
& 4 & 28 & 8 & 9 & 36 & 4.7 & 4.3 & 39 & 14 & 58 & 4.0\\
& 8 & 28 & 2 & 3 & 24 & 7.0 & 6.7 & 39 & 7 & 64 & 3.7\\
& $\infty$ & 28 & 1 & 1 & 43 & 3.9 & 3.9 & 39 & 2 & 62 & 3.7\\
12 & 2 & 28 & 15 & 16 & 32 & 10.5 & 7.8 & 39 & 26 & 54 & 8.7\\
& 4 & 28 & 6 & 7 & 30 & 11.2 & 9.5 & 39 & 14 & 60 & 7.8\\
& 8 & 28 & 1 & 1 & 16 & 21.0 & 19.3 & 39 & 3 & 32 & 14.6\\
& $\infty$ & 28 & 1 & 2 & 34 & 9.9 & 9.5 & 39 & 2 & 49 & 9.6\\
\bottomrule
\end{tabular}
\end{table}

\begin{table}[t]
\caption{Moderate coupling ($p=16$, $c=0.5$, $\fb=4$). Same conventions as Table~\ref{tab:c08}.}
\label{tab:c05}
\centering
\begin{tabular}{@{}llrrrrrrrrrr@{}}
\toprule
& & \multicolumn{6}{c}{statistical tolerance} & \multicolumn{4}{c}{strict tolerance}\\
\cmidrule(lr){3-8}\cmidrule(lr){9-12}
$M$ & $Q$ & $S_J$ & $K$ & $K_{\max}$ & $S_{P}$ & $G^0$ & $G(16)$ & $S_J$ & $K$ & $S_{P}$ & $G^0$\\
\midrule
\multicolumn{12}{@{}l}{\emph{Coordinate learner}}\\
6 & 2 & 23 & 13 & 14 & 28 & 4.9 & 4.2 & 31 & 20 & 42 & 4.4\\
& 4 & 23 & 7 & 8 & 32 & 4.3 & 4.0 & 31 & 11 & 48 & 3.9\\
& 8 & 23 & 2 & 3 & 24 & 5.8 & 5.5 & 31 & 4 & 40 & 4.7\\
& $\infty$ & 23 & 1 & 2 & 41 & 3.4 & 3.3 & 31 & 2 & 58 & 3.2\\
12 & 2 & 23 & 12 & 13 & 27 & 10.2 & 7.6 & 31 & 20 & 42 & 8.9\\
& 4 & 23 & 4 & 5 & 20 & 13.8 & 11.8 & 31 & 9 & 40 & 9.3\\
& 8 & 23 & 1 & 2 & 16 & 17.2 & 15.9 & 31 & 3 & 32 & 11.6\\
& $\infty$ & 23 & 1 & 2 & 31 & 8.9 & 8.5 & 31 & 3 & 55 & 6.8\\
\midrule
\multicolumn{12}{@{}l}{\emph{Residual-fitting learner}}\\
6 & 2 & 17 & 9 & 10 & 20 & 5.1 & 4.4 & 25 & 16 & 35 & 4.3\\
& 4 & 17 & 6 & 6 & 26 & 3.9 & 3.6 & 25 & 9 & 40 & 3.8\\
& 8 & 17 & 1 & 1 & 16 & 6.4 & 6.1 & 25 & 3 & 32 & 4.7\\
& $\infty$ & 17 & 1 & 1 & 35 & 2.9 & 2.9 & 25 & 2 & 50 & 3.0\\
12 & 2 & 17 & 11 & 13 & 24 & 8.5 & 6.3 & 25 & 17 & 36 & 8.3\\
& 4 & 17 & 3 & 3 & 16 & 12.8 & 10.9 & 25 & 7 & 32 & 9.4\\
& 8 & 17 & 1 & 2 & 16 & 12.8 & 11.8 & 25 & 2 & 24 & 12.5\\
& $\infty$ & 17 & 1 & 2 & 27 & 7.6 & 7.2 & 25 & 2 & 39 & 7.7\\
\bottomrule
\end{tabular}
\end{table}

\begin{figure}[htbp]
\centering
\includegraphics[width=0.9\linewidth]{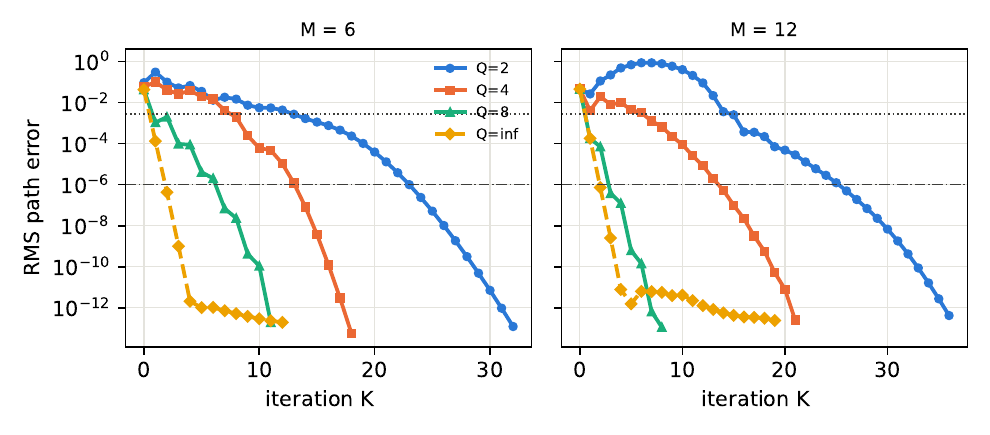}
\caption{Strong coupling, residual-fitting learner: root mean square of the path error against the number $K$ of Parareal iterations, for $M=6$ and $M=12$ and $Q=2,4,8,\infty$, the last one labelled ``inf'' in the legend. Dotted and dash-dotted lines: statistical and strict tolerances.}
\label{fig:c08}
\end{figure}

Tables~\ref{tab:c08} and~\ref{tab:c05} report the sweep counts. Even when it starts from the coarse trajectory, pure block relaxation needs $37$ sweeps with the coordinate learner and $28$ sweeps with the residual-fitting learner to reach the statistical tolerance in the strongly coupled design, and $48$ and $39$ sweeps to reach the strict tolerance. In the moderately coupled design, these numbers are $23$ and $17$, and $31$ and $25$.

The coupled method reaches both tolerances in every configuration, for every $Q\ge2$ and both learners. The largest gains are obtained with $M=12$ subintervals and $Q=8$ sweeps per iteration in every case; for the residual-fitting learner in the moderately coupled design, $Q=4$ gives the same gain. In the strongly coupled design, this choice needs $K=2$ iterations and $S_P=24$ sweeps with the coordinate learner, and $K=1$ and $S_P=16$ with the residual-fitting learner, against $37$ and $28$ sweeps for pure relaxation. The total number of sweeps is therefore smaller than for pure relaxation, and the gains $G^0=18.5$ and $21.0$ exceed the number of subintervals, as in some of the cases reported by \citet[Tables~7, 9 and~13]{BuiJaphetMadayOmnes2022}. Including the sequential coarse work with $r=16$ only reduces these gains to $17.0$ and $19.3$, because few iterations are needed. This value of $r$ is conservative, since the ratios measured in Section~\ref{subsec:timing} are about $4.1$ for the coordinate learner and $8.9$ for the residual-fitting learner. In the moderately coupled design, the same choice gives $G^0=17.2$ and $12.8$. At the strict tolerance, the gains for $M=12$ and $Q=8$ are $12.0$ and $14.6$ in the strongly coupled design and $11.6$ and $12.5$ in the moderately coupled design.

Iterating the relaxation to convergence on each subinterval needs only one to three Parareal iterations, but many sweeps per iteration, and it is never the cheapest choice for $M=12$: its gains are $11.4$ and $9.9$ in the strongly coupled design. With only two sweeps per iteration, the method needs between $9$ and $31$ iterations. The total work is thus minimized by an intermediate number of sweeps, as observed by \citet[Tables~1 and~5]{BuiJaphetMadayOmnes2022} for parabolic equations. Doubling the number of subintervals from $6$ to $12$ multiplies the gain by a factor between $1.7$ and $4.6$, because each sweep is more effective on a shorter subinterval, as predicted by the factor $(C_F\Delta)^Q/Q!$ of Lemma~\ref{lem:volterra}.

Figure~\ref{fig:c08} shows the error histories. For $Q=2$ and $M=12$, the error first grows by about one order of magnitude during the first iterations, and then decreases geometrically. Theorem~\ref{thm:B} allows such a transient growth, since its constant $C_{**}$ exceeds one, and Theorem~\ref{thm:A} excludes divergence for the coordinate learner. For $Q\ge4$, the error decreases from the first iteration on.

\begin{table}[t]
\caption{Many features ($p=64$, $c=0.8$, $\fb=8$), $10$ replications. Same conventions as Table~\ref{tab:c08}; $>60$: the tolerance is not reached within $60$ Parareal iterations.}
\label{tab:p64}
\centering
\begin{tabular}{@{}llrrrrrrrrrr@{}}
\toprule
& & \multicolumn{6}{c}{statistical tolerance} & \multicolumn{4}{c}{strict tolerance}\\
\cmidrule(lr){3-8}\cmidrule(lr){9-12}
$M$ & $Q$ & $S_J$ & $K$ & $K_{\max}$ & $S_{P}$ & $G^0$ & $G(16)$ & $S_J$ & $K$ & $S_{P}$ & $G^0$\\
\midrule
\multicolumn{12}{@{}l}{\emph{Coordinate learner}}\\
6 & 2 & 133 & $>60$ & $>60$ & -- & -- & -- & 150 & $>60$ & -- & --\\
& 4 & 133 & 35 & 36 & 144 & 5.5 & 5.1 & 150 & 42 & 170 & 5.3\\
& 8 & 133 & 19 & 20 & 160 & 5.0 & 4.8 & 150 & 23 & 192 & 4.7\\
& $\infty$ & 133 & 2 & 2 & 156 & 5.1 & 5.1 & 150 & 3 & 198 & 4.6\\
12 & 2 & 133 & $>60$ & $>60$ & -- & -- & -- & 150 & $>60$ & -- & --\\
& 4 & 133 & 36 & 36 & 146 & 10.9 & 9.3 & 150 & 46 & 186 & 9.7\\
& 8 & 133 & 22 & 22 & 184 & 8.7 & 8.0 & 150 & 26 & 216 & 8.4\\
& $\infty$ & 133 & 2 & 2 & 106 & 15.1 & 14.8 & 150 & 3 & 134 & 13.4\\
\midrule
\multicolumn{12}{@{}l}{\emph{Residual-fitting learner}}\\
6 & 2 & 100 & 49 & 50 & 100 & 6.0 & 5.1 & 116 & $>60$ & -- & --\\
& 4 & 100 & 26 & 27 & 108 & 5.5 & 5.1 & 116 & 33 & 136 & 5.1\\
& 8 & 100 & 14 & 15 & 120 & 5.0 & 4.8 & 116 & 18 & 152 & 4.6\\
& $\infty$ & 100 & 2 & 2 & 128 & 4.7 & 4.6 & 116 & 3 & 163 & 4.3\\
12 & 2 & 100 & 50 & 52 & 102 & 11.7 & 8.7 & 116 & $>60$ & -- & --\\
& 4 & 100 & 26 & 27 & 106 & 11.3 & 9.6 & 116 & 36 & 148 & 9.4\\
& 8 & 100 & 18 & 18 & 152 & 7.9 & 7.2 & 116 & 22 & 184 & 7.6\\
& $\infty$ & 100 & 2 & 2 & 88 & 13.5 & 13.2 & 116 & 3 & 112 & 12.4\\
\bottomrule
\end{tabular}
\end{table}

Table~\ref{tab:p64} reports the design with $p=64$ features, which is harder for block relaxation: pure relaxation needs $133$ and $100$ sweeps to reach the statistical tolerance, against $37$ and $28$ for $p=16$. With at least four sweeps per iteration, the coupled method reaches both tolerances in every case, with gains between $4.3$ and $15.1$. For $M=12$, the largest gains are now obtained by iterating the relaxation to convergence on each subinterval, with $G^0=15.1$ and $13.5$ at the statistical tolerance and $13.4$ and $12.4$ at the strict tolerance, followed by $Q=4$, with $10.9$ and $11.3$. With two sweeps per iteration, the tolerance is not reached within $60$ iterations, except for the residual-fitting learner at the statistical tolerance, which needs $49$ and $50$ iterations. This agrees with Theorem~\ref{thm:B}: in the first replication, the constant $C_F=\kappa_\Lambda^2$ equals $25.0$ for $p=64$ against $6.0$ for $p=16$, so that the threshold $Q_0$ is larger, while Theorem~\ref{thm:A} still guarantees convergence for every $Q$, but without a rate. A larger number of features therefore calls for more sweeps per iteration.

\subsection{Real data}\label{subsec:realdata}

We use the superconductivity data of \citet{Hamidieh2018}, available from the UCI Machine Learning Repository \citep{UCISupercond}. It contains $21\,263$ superconducting materials and $81$ features computed from their chemical formulas, and the response is the critical temperature. Apart from the number of elements, each feature is one of ten statistics of one of eight elemental properties: atomic mass, first ionization energy, atomic radius, density, electron affinity, fusion heat, thermal conductivity and valence. The ten statistics are the mean, geometric mean, entropy, range and standard deviation of the property over the elements of the material, each computed with and without weighting by the proportions of the elements. The ten statistics of a property form one block, and the number of elements is added to the atomic-mass block, which gives $\fb=8$ blocks of $10$ or $11$ features. This is the natural vertical partition of these data, since each block is computed from a different table of elemental properties.

In each of $20$ replications, disjoint training and validation samples of size $n=1764$ are drawn at random without replacement, and the features and response are standardized with the means and standard deviations of the training sample. The validation loss is the quadratic loss on the validation sample, as in Section~\ref{subsec:design}, and all other settings are those of Section~\ref{subsec:design}. The design is very ill-conditioned and strongly coupled across blocks: in the first replication, the eigenvalues of $H_n$ range from $4.6\times10^{-5}$ to $31.8$, and the largest correlation between features of different blocks is $0.998$. The median optimized shift is $\mu^\star=10.9$, with $\rho_0=6.83$ without shift. Since $H^{\rm blk}\succeq0$, the smallest eigenvalue of $H_\Lambda^{-1/2}H_nH_\Lambda^{-1/2}$ is at most $\lambda_{\min}(H_n)/\mu^\star$, so that $1-\rho_{\mu^\star I}<10^{-5}$. Theorem~\ref{thm:A} still applies, since it only requires $\rho_\Lambda\le1$, but its energy contraction estimate is weak on these data. This does not determine the convergence of the sweeps on a bounded time interval, which is superlinear by Lemma~\ref{lem:volterra} whatever the conditioning of $H_n$.

\begin{table}[t]
\caption{Superconductivity data with $n=1764$, $p=81$ and $\fb=8$ property blocks, $20$ replications. Same conventions as Table~\ref{tab:c08}.}
\label{tab:supercond}
\centering
\begin{tabular}{@{}llrrrrrrrrrr@{}}
\toprule
& & \multicolumn{6}{c}{statistical tolerance} & \multicolumn{4}{c}{strict tolerance}\\
\cmidrule(lr){3-8}\cmidrule(lr){9-12}
$M$ & $Q$ & $S_J$ & $K$ & $K_{\max}$ & $S_{P}$ & $G^0$ & $G(16)$ & $S_J$ & $K$ & $S_{P}$ & $G^0$\\
\midrule
\multicolumn{12}{@{}l}{\emph{Coordinate learner}}\\
6 & 2 & 54 & 29 & 31 & 60 & 5.4 & 4.6 & 98 & 53 & 108 & 5.4\\
& 4 & 54 & 14 & 16 & 60 & 5.4 & 5.0 & 98 & 28 & 116 & 5.1\\
& 8 & 54 & 10 & 10 & 88 & 3.7 & 3.5 & 98 & 16 & 136 & 4.3\\
& $\infty$ & 54 & 1 & 1 & 80 & 4.0 & 4.0 & 98 & 3 & 144 & 4.1\\
12 & 2 & 54 & 27 & 28 & 56 & 11.6 & 8.6 & 98 & 58 & 118 & 10.0\\
& 4 & 54 & 18 & 19 & 76 & 8.5 & 7.3 & 98 & 32 & 132 & 8.9\\
& 8 & 54 & 6 & 8 & 56 & 11.6 & 10.6 & 98 & 17 & 144 & 8.2\\
& $\infty$ & 54 & 1 & 1 & 56 & 11.6 & 11.3 & 98 & 3 & 102 & 11.5\\
\midrule
\multicolumn{12}{@{}l}{\emph{Residual-fitting learner}}\\
6 & 2 & 43 & 23 & 24 & 48 & 5.4 & 4.6 & 82 & 45 & 92 & 5.3\\
& 4 & 43 & 12 & 12 & 52 & 5.0 & 4.6 & 82 & 24 & 100 & 4.9\\
& 8 & 43 & 8 & 9 & 72 & 3.6 & 3.4 & 82 & 14 & 120 & 4.1\\
& $\infty$ & 43 & 1 & 1 & 71 & 3.6 & 3.6 & 82 & 3 & 128 & 3.9\\
12 & 2 & 43 & 21 & 23 & 44 & 11.7 & 8.7 & 82 & 49 & 100 & 9.8\\
& 4 & 43 & 17 & 17 & 72 & 7.2 & 6.1 & 82 & 27 & 112 & 8.8\\
& 8 & 43 & 2 & 3 & 24 & 21.5 & 19.8 & 82 & 13 & 112 & 8.8\\
& $\infty$ & 43 & 1 & 1 & 51 & 10.1 & 9.9 & 82 & 3 & 92 & 10.7\\
\bottomrule
\end{tabular}
\end{table}

\begin{figure}[htbp]
\centering
\includegraphics[width=0.9\linewidth]{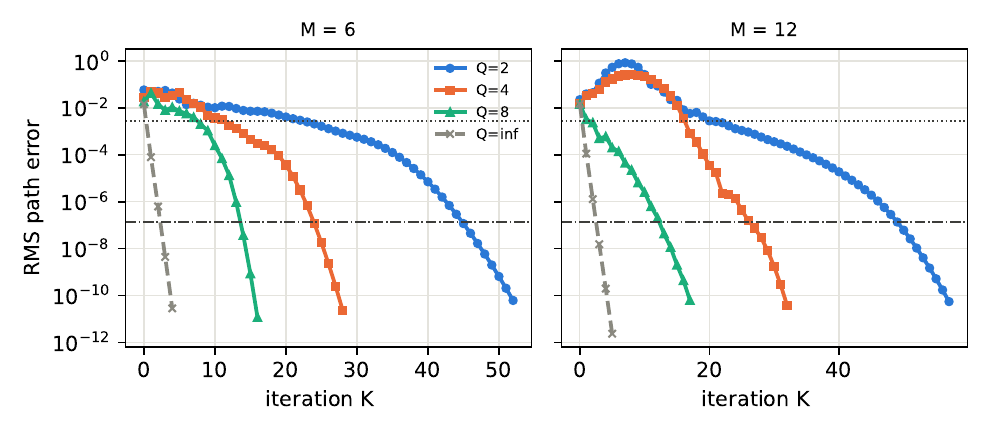}
\caption{Superconductivity data, residual-fitting learner: root mean square of the path error against the number $K$ of Parareal iterations, for $M=6$ and $M=12$ and $Q=2,4,8,\infty$, the last one labelled ``inf'' in the legend. Dotted and dash-dotted lines: statistical and strict tolerances.}
\label{fig:supercond}
\end{figure}

Table~\ref{tab:supercond} reports the sweep counts. Pure block relaxation needs $54$ sweeps with the coordinate learner and $43$ sweeps with the residual-fitting learner to reach the statistical tolerance, and $98$ and $82$ sweeps to reach the strict tolerance, more than in the strongly coupled synthetic design with $p=16$. The coupled method reaches both tolerances in every configuration, with gains between $3.6$ and $21.5$. Its sweeps cover a subinterval of length $\Delta$ only, so that its total number of sweeps $S_P$ may exceed $S_J$ while the gain still exceeds one. For $M=12$ and $Q=8$, it needs $K=6$ iterations and $S_P=56$ sweeps with the coordinate learner, and $K=2$ and $S_P=24$ with the residual-fitting learner, so that $G^0=11.6$ and $21.5$. At the strict tolerance and for $M=12$, the largest gains, $11.5$ and $10.7$, are obtained by iterating the relaxation to convergence on each subinterval, followed by $Q=8$, with $8.2$ and $8.8$. Figure~\ref{fig:supercond} shows the same behaviour as for the synthetic designs, with a transient growth for $Q=2$ and $M=12$ followed by a geometric decrease whose rate improves with $Q$.

\paragraph{Statistical output} The tolerances above compare paths, whereas a user of
boosting is interested in the fitted model. We therefore draw $20$ further replications, each with training and validation samples of size $n=1764$ and a test sample made of the remaining $21\,263-2n=17\,735$ observations, and compare the fitted coefficients at the time selected by validation over $[0.4,3.6]$ and their mean squared error on the standardized test sample, for sequential boosting, for block relaxation alone and for Parareal--Jacobi with $M=6$, $Q=4$ and with $M=12$, $Q=8$, each stopped at the statistical tolerance.

\begin{table}[t]
\caption{Superconductivity data, $n=1764$, $20$ replications: comparison of each method with sequential boosting. $K$ is the median number of Parareal iterations, ``coef.'' the largest relative difference of the fitted coefficients, ``MSE'' the median test mean squared error, and $|\Delta\mathrm{MSE}|$ the largest relative difference of the test error.}
\label{tab:stats}
\centering
\small
\begin{tabular}{@{}llrrrr@{}}
\toprule
Learner & Method & $K$ & Coef. & MSE & $|\Delta\mathrm{MSE}|$\\
\midrule
Coordinate & Sequential boosting & -- & -- & 0.3307 & --\\
& Block relaxation & -- & $4.9\times10^{-3}$ & 0.3307 & $2.5\times10^{-4}$\\
& Parareal--Jacobi, $M=6$, $Q=4$ & 14 & $4.0\times10^{-3}$ & 0.3307 & $1.4\times10^{-4}$\\
& Parareal--Jacobi, $M=12$, $Q=8$ & 5 & $5.1\times10^{-3}$ & 0.3307 & $1.6\times10^{-4}$\\
\midrule
Residual-fitting & Sequential boosting & -- & -- & 0.3374 & --\\
& Block relaxation & -- & $5.3\times10^{-3}$ & 0.3375 & $2.0\times10^{-4}$\\
& Parareal--Jacobi, $M=6$, $Q=4$ & 12 & $3.8\times10^{-3}$ & 0.3374 & $1.1\times10^{-4}$\\
& Parareal--Jacobi, $M=12$, $Q=8$ & 2 & $6.3\times10^{-3}$ & 0.3374 & $1.8\times10^{-4}$\\
\bottomrule
\end{tabular}
\end{table}

Table~\ref{tab:stats} reports the results. The fitted coefficients of Parareal--Jacobi differ from those of sequential boosting by at most $0.63\%$ in relative norm, and the test errors by at most $1.8\times10^{-4}$ in relative terms, so that the median test errors agree to four digits. Block relaxation alone behaves in the same way. On these data, Parareal--Jacobi thus produces a close approximation to the fitted model of sequential boosting, in agreement with Corollary~\ref{cor:C}.

\paragraph{Larger sample} To examine how the comparison changes with the sample size, we repeat
the distributed timings of Section~\ref{subsec:distributed} on the superconductivity data with $n=5000$ training and $5000$ validation observations, that is $N=1\,414\,212$ boosting steps, with the same settings and the latencies up to $1$\,ms.

\begin{table}[t]
\caption{Superconductivity data with $n=5000$ and $N=1\,414\,212$: elapsed times in seconds with the features distributed over processes. Same conventions as Table~\ref{tab:dist}, including the mark $^\dagger$ for single runs.}
\label{tab:dist5000}
\centering
\small
\begin{tabular}{@{}lrrrrrrr@{}}
\toprule
& & & & \multicolumn{4}{c}{one-way latency per exchange}\\
\cmidrule(lr){5-8}
Method & Proc. & $K$ & Exch. & native & $2\,\mu$s & $40\,\mu$s & $1$\,ms\\
\midrule
\multicolumn{8}{@{}l}{\emph{Coordinate learner}}\\
Sequential boosting & 1 & -- & 0 & 0.637 & -- & -- & --\\
Sequential boosting & 2 & -- & 1\,414\,212 & 3.61 & 5.39 & 32.2$^\dagger$ & 711$^\dagger$\\
Block relaxation & 2 & -- & 52 & 8.18 & 9.23 & 28.8$^\dagger$ & 651$^\dagger$\\
Parareal--Jacobi, $Q=4$ & 12 & 14 & 89 & 6.54 & 7.00 & 10.3 & 129$^\dagger$\\
Parareal--Jacobi, $Q=8$ & 12 & 10 & 109 & 8.81 & 9.74 & 14.4 & 188$^\dagger$\\
\midrule
\multicolumn{8}{@{}l}{\emph{Residual-fitting learner}}\\
Sequential boosting & 1 & -- & 0 & 0.671 & -- & -- & --\\
Sequential boosting & 2 & -- & 1\,414\,212 & 3.60 & 5.44 & 32.4$^\dagger$ & 711$^\dagger$\\
Block relaxation & 2 & -- & 41 & 7.35 & 8.22 & 23.6$^\dagger$ & 515$^\dagger$\\
Parareal--Jacobi, $Q=4$ & 12 & 12 & 77 & 6.03 & 6.22 & 9.37 & 112$^\dagger$\\
Parareal--Jacobi, $Q=8$ & 12 & 9 & 99 & 8.46 & 8.83 & 13.1 & 172$^\dagger$\\
\bottomrule
\end{tabular}
\end{table}

Table~\ref{tab:dist5000} reports the results. The numbers of iterations hardly change with the sample size: block relaxation needs $52$ and $41$ sweeps, against $58$ and $46$ with $n=1764$ in the same timing runs, and Parareal--Jacobi with $Q=4$ needs $14$ and $12$ Parareal iterations, against $16$ and $11$. The relative performance of the methods is also unchanged. From $40\,\mu$s on, Parareal--Jacobi is the fastest distributed method: with $Q=4$, it is $3.1$ and $3.5$ times faster than distributed sequential boosting at $40\,\mu$s and $5.5$ and $6.3$ times faster at $1$\,ms, and $2.8$ and $2.5$, then $5.1$ and $4.6$ times faster than block relaxation. The speedups are close to those obtained with $n=1764$, because the number of exchanges of sequential boosting and the volume of the waveforms exchanged by the relaxation methods both grow linearly with the number of boosting steps. The advantage of Parareal--Jacobi is thus maintained as the sample size grows, with the same number of iterations.

\subsection{Measured costs and time-parallel timings}\label{subsec:timing}

We now measure the unit costs entering the model of Section~\ref{sec:cost} and time a parallel implementation with $M=6$ subintervals, one worker process per subinterval. Each worker stores the waveform of its subinterval, so that the waveform used as initial guess never leaves the worker; each Parareal iteration sends the current starting states to the workers and receives the fine endpoints. The coarse propagator runs on the main process, which keeps the coarse values of the previous iteration. In the final sweep, each worker reconstructs its part of the path, evaluates the validation criterion on it, and returns its minimum. The reference is sequential block relaxation on one process, started from the coarse Euler trajectory interpolated on the fine grid, with the same validation. Both methods use the data and learner draws of the first replication, and the numbers $K$ and $S_J$ needed for the statistical tolerance, which are determined beforehand in an untimed run against the sequential path, as described in Section~\ref{subsec:design}, and checked again after timing. Each configuration is timed $15$ times after $3$ warm-up runs, and we report medians. Numerical libraries are restricted to one thread. All timings in this paper were measured on a laptop with an Intel Core i7-13800H processor and $16$\,GB of memory, with Python 3.12.3, NumPy 2.5.4 and Numba 0.68.1.

\begin{table}[t]
\caption{Unit costs in nanoseconds, measured on one process with $n=1764$ and $p=16$: $c_F$ is one fine step of a sweep, $c_G$ one coarse Euler step, and $c_V$ the evaluation of the validation criterion per fine step.}
\label{tab:units}
\centering
\begin{tabular}{@{}llrrrr@{}}
\toprule
Design & Learner & $c_F$ & $c_G$ & $c_V$ & $r=c_G/c_F$\\
\midrule
$c=0.8$, $\mathfrak b=8$ & coordinate & 13.0 & 53.0 & 223.9 & 4.1\\
$c=0.8$, $\mathfrak b=8$ & residual-fitting & 48.2 & 427.3 & 221.8 & 8.9\\
$c=0.5$, $\mathfrak b=4$ & coordinate & 12.8 & 53.2 & 219.1 & 4.1\\
$c=0.5$, $\mathfrak b=4$ & residual-fitting & 47.3 & 422.4 & 261.5 & 8.9\\
\bottomrule
\end{tabular}
\end{table}

\begin{table}[t]
\caption{Elapsed times in milliseconds with $M=6$ worker processes, medians of $15$ runs. ``Coarse'': for block relaxation, the coarse Euler trajectory with $MJ$ steps and its linear interpolation onto the $N+1$ fine grid points, which form its initial waveform; for Parareal--Jacobi, the coarse prediction and the coarse corrections. ``Fine'': for block relaxation, the sweeps; for Parareal--Jacobi, the compute time of the slowest worker summed over the Parareal iterations. ``Comm.'': the remaining time of the fine stage of Parareal--Jacobi, which includes communication, synchronization and the construction of the initial waveforms on the workers. ``Valid.'': the computation of the path and of the validation criterion. All initialization costs are included in the total of both methods. ``Speedup'' is the ratio of the time of block relaxation to that of Parareal--Jacobi, and ``model'' is the same ratio predicted from the unit costs of Table~\ref{tab:units}, without communication.}
\label{tab:timing}
\centering
\small
\begin{tabular}{@{}lrrrrrrrrrr@{}}
\toprule
Method & $Q$ & $K$ & sweeps & total & coarse & fine & comm. & valid. & speedup & model\\
\midrule
\multicolumn{11}{@{}l}{\emph{$c=0.8$, $\mathfrak b=8$, coordinate learner}}\\
Block relaxation & -- & -- & 36 & 347.7 & 50.0 & 204.3 & -- & 93.5 & 1.00 & 1.00\\
Parareal--Jacobi & 2 & 18 & 38 & 202.5 & 5.4 & 134.3 & 22.1 & 42.0 & 1.72 & 5.61\\
Parareal--Jacobi & 4 & 10 & 44 & 183.5 & 2.0 & 134.9 & 14.3 & 32.3 & 1.89 & 5.13\\
Parareal--Jacobi & 8 & 5 & 48 & 172.6 & 0.9 & 132.7 & 10.9 & 28.1 & 2.02 & 4.86\\
\midrule
\multicolumn{11}{@{}l}{\emph{$c=0.8$, $\mathfrak b=8$, residual-fitting learner}}\\
Block relaxation & -- & -- & 27 & 449.9 & 41.7 & 343.0 & -- & 65.1 & 1.00 & 1.00\\
Parareal--Jacobi & 2 & 15 & 32 & 193.7 & 12.1 & 137.9 & 16.3 & 27.6 & 2.32 & 4.78\\
Parareal--Jacobi & 4 & 8 & 36 & 199.3 & 7.0 & 149.7 & 13.2 & 28.2 & 2.26 & 4.48\\
Parareal--Jacobi & 8 & 2 & 24 & 131.4 & 2.3 & 90.2 & 9.7 & 29.3 & 3.42 & 6.50\\
\midrule
\multicolumn{11}{@{}l}{\emph{$c=0.5$, $\mathfrak b=4$, coordinate learner}}\\
Block relaxation & -- & -- & 22 & 202.0 & 38.3 & 98.5 & -- & 65.2 & 1.00 & 1.00\\
Parareal--Jacobi & 2 & 13 & 28 & 140.2 & 2.4 & 92.2 & 14.8 & 30.8 & 1.44 & 5.06\\
Parareal--Jacobi & 4 & 7 & 32 & 138.8 & 1.2 & 96.5 & 11.8 & 29.8 & 1.46 & 4.71\\
Parareal--Jacobi & 8 & 2 & 24 & 109.0 & 0.5 & 69.2 & 9.3 & 28.9 & 1.85 & 5.67\\
\midrule
\multicolumn{11}{@{}l}{\emph{$c=0.5$, $\mathfrak b=4$, residual-fitting learner}}\\
Block relaxation & -- & -- & 16 & 321.6 & 41.9 & 214.2 & -- & 65.3 & 1.00 & 1.00\\
Parareal--Jacobi & 2 & 9 & 20 & 138.8 & 7.4 & 88.5 & 12.7 & 29.1 & 2.32 & 4.71\\
Parareal--Jacobi & 4 & 5 & 24 & 147.1 & 4.7 & 103.1 & 11.0 & 28.4 & 2.19 & 4.21\\
Parareal--Jacobi & 8 & 1 & 16 & 107.3 & 1.5 & 68.7 & 9.1 & 29.3 & 3.00 & 5.90\\
\bottomrule
\end{tabular}
\end{table}

Table~\ref{tab:units} gives the unit costs. A coarse Euler step costs $4.1$ times a fine coordinate step and $8.9$ times a fine residual-fitting step, below the value $r=16$ used in Tables~\ref{tab:c08} and~\ref{tab:c05}. The coarse steps of Parareal--Jacobi therefore take only $0.5$ to $12$\,ms in Table~\ref{tab:timing}, as assumed in the model. For block relaxation, the ``coarse'' column, $38$ to $50$\,ms, is dominated by the interpolation of the coarse trajectory onto the $296\,353$ fine grid points: the $MJ=1086$ Euler steps themselves take less than $0.5$\,ms. Parareal--Jacobi builds its initial waveforms on the workers, where the corresponding cost appears in the ``comm.'' column. The evaluation of the validation criterion costs about $220$\,ns per fine step, which is much more than a fine coordinate step; it accounts for a large share of both elapsed times and is not counted in the sweep-count gains.

Table~\ref{tab:timing} reports the elapsed times. Parareal--Jacobi is faster than block relaxation on one process in every configuration, and the largest speedups are obtained with $Q=8$. They are $3.42$ and $3.00$ for the residual-fitting learner and $2.02$ and $1.85$ for the coordinate learner, in the strongly and moderately coupled designs respectively. The model of Section~\ref{sec:cost}, which ignores communication and memory contention, predicts $4.9$ to $6.5$. The measured cost per fine step on six concurrent processes is $56$ to $72$\,ns for the coordinate learner and $76$ to $90$\,ns for the residual-fitting learner, against $13$ and $48$\,ns on one process. The coordinate step performs little arithmetic per memory access, so that concurrent sweeps compete for memory bandwidth. Communication, synchronization and the initialization of the waveforms take $9$ to $22$\,ms per run. These overheads are fixed or proportional to the memory traffic, so the realized speedup is closer to the model for the more expensive residual-fitting learner, and it should increase further with the cost of the learner.

\subsection{Feature-distributed computation}\label{subsec:distributed}

We finally consider the setting in which the features, and hence the coefficients, are distributed over processes, as in the vertical partitions mentioned in the introduction. The blocks are split into $G=2$ groups of equal size, each owned by one process, and we compare three methods.
\begin{itemize}
\item \emph{distributed sequential boosting}, with $G$ processes. At fine step $\ell$, only the owner of the drawn coordinate updates it, after receiving the increment of step $\ell-1$; it then publishes its own increment, which the other process uses to update its residuals. This exact implementation of the sequential algorithm has $N$ synchronizations on its critical path, and a message crosses the network whenever two consecutive steps have different owners;
\item \emph{block relaxation} with $G$ processes, started from the coarse trajectory: one exchange of waveforms on $[0,T]$ per sweep, $S_J$ exchanges in total;
\item \emph{Parareal--Jacobi} with $M=6$ subintervals and $M\times G=12$ processes. The processes of subinterval $j$ exchange their waveforms on $[T_j,T_{j+1}]$ after each sweep, simultaneously for all subintervals, and each Parareal iteration adds one exchange of endpoints and starting values with the coarse solver, which gives $(K+1)Q+2K+1$ exchanges on the critical path.
\end{itemize}
The processes share memory and synchronize through flags, so that the native cost of an exchange is measured: $0.1\,\mu$s one way, comparable to the on-node latencies of $0.2$ to $0.4\,\mu$s reported by \citet{FreyEtAl2024}. A network is emulated by charging every exchange on the critical path its latency $\alpha$ plus its volume divided by the bandwidth, by a busy wait on the receiving side once the data are available. We use measured values: a one-way latency of $2\,\mu$s and $200$\,Gbit/s for a high-performance interconnect, whose off-node MPI latencies are $1.7$ to $2.5\,\mu$s \citep{FreyEtAl2024}; $40\,\mu$s and $10$\,Gbit/s between two virtual machines of one cloud zone, whose TCP round-trip times are $43$ to $94\,\mu$s \citep{PhanekhamJones2020}; and $1$\,ms and $300$\,Mbit/s between sites, at the lower end of the latencies of $1$ to $30$\,ms considered low in vertical federated learning \citep{WangEtAl2023}, with the bandwidth of \citet{FuEtAl2022}. For the real data we add a wide-area link with $10$\,ms and $300$\,Mbit/s.

All runs take place on one machine, so these are timings under emulated network conditions, not measurements on a distributed system. The emulation assumes a fully connected network in which each pair of communicating processes has its own link with the stated latency and bandwidth. Exchanges that take place at the same time, such as those of the $M$ subintervals of Parareal--Jacobi after a sweep, or the endpoints sent by all processes to the coarse solver, therefore do not share bandwidth.

Each method uses the data and learner draws of the first replication, $n=1764$, and the numbers $S_J$ and $K$ needed for the statistical tolerance, determined beforehand in an untimed run against the sequential path, as in Section~\ref{subsec:timing}. The results are checked after timing: the distributed sequential path agrees with the sequential path up to $3\times10^{-13}$, and the other methods meet the statistical tolerance. We report the median of $5$ runs after one warm-up run; runs longer than $20$\,s are performed once. The code is written in Python with Numba; the distributed sequential algorithm therefore includes an interpreter overhead of a few hundred nanoseconds per step, which is negligible from $40\,\mu$s on. For reference, Table~\ref{tab:dist} also reports sequential boosting on one process, with all features on the same machine.

\begin{table}[t]
\caption{Elapsed times in seconds with the features distributed over processes: medians of $5$ runs, except for the entries marked $^\dagger$, which exceeded $20$\,s and were run once. ``Proc.'' is the number of processes, $K$ the number of Parareal iterations, and ``Exch.'' the number of exchanges on the critical path; ``native'' refers to shared memory without emulation. The first row of each block is sequential boosting on one process, without distribution.}
\label{tab:dist}
\centering
\small
\begin{tabular}{@{}lrrrrrrrr@{}}
\toprule
& & & & \multicolumn{5}{c}{one-way latency per exchange}\\
\cmidrule(lr){5-9}
Method & Proc. & $K$ & Exch. & native & $2\,\mu$s & $40\,\mu$s & $1$\,ms & $10$\,ms\\
\midrule
\multicolumn{9}{@{}l}{\emph{Strong coupling ($p=16$, $c=0.8$), coordinate learner}}\\
Sequential boosting & 1 & -- & 0 & 0.020 & -- & -- & -- & --\\
Sequential boosting & 2 & -- & 296\,352 & 0.314 & 0.646 & 6.30 & 149$^\dagger$ & --\\
Block relaxation & 2 & -- & 36 & 0.254 & 0.264 & 0.819 & 18.5 & --\\
Parareal--Jacobi, $Q=4$ & 12 & 10 & 65 & 0.194 & 0.197 & 0.291 & 4.00 & --\\
Parareal--Jacobi, $Q=8$ & 12 & 5 & 59 & 0.207 & 0.209 & 0.315 & 4.33 & --\\
\midrule
\multicolumn{9}{@{}l}{\emph{Strong coupling ($p=16$, $c=0.8$), residual-fitting learner}}\\
Sequential boosting & 1 & -- & 0 & 0.028 & -- & -- & -- & --\\
Sequential boosting & 2 & -- & 296\,352 & 0.336 & 0.675 & 6.32 & 149$^\dagger$ & --\\
Block relaxation & 2 & -- & 27 & 0.276 & 0.299 & 0.699 & 14.0 & --\\
Parareal--Jacobi, $Q=4$ & 12 & 8 & 53 & 0.201 & 0.220 & 0.312 & 3.32 & --\\
Parareal--Jacobi, $Q=8$ & 12 & 2 & 29 & 0.161 & 0.163 & 0.216 & 2.20 & --\\
\midrule
\multicolumn{9}{@{}l}{\emph{Moderate coupling ($p=16$, $c=0.5$), coordinate learner}}\\
Sequential boosting & 1 & -- & 0 & 0.020 & -- & -- & -- & --\\
Sequential boosting & 2 & -- & 296\,352 & 0.329 & 0.676 & 6.31 & 149$^\dagger$ & --\\
Block relaxation & 2 & -- & 22 & 0.168 & 0.185 & 0.523 & 11.3 & --\\
Parareal--Jacobi, $Q=4$ & 12 & 7 & 47 & 0.155 & 0.162 & 0.224 & 2.91 & --\\
Parareal--Jacobi, $Q=8$ & 12 & 2 & 29 & 0.133 & 0.136 & 0.185 & 2.18 & --\\
\midrule
\multicolumn{9}{@{}l}{\emph{Moderate coupling ($p=16$, $c=0.5$), residual-fitting learner}}\\
Sequential boosting & 1 & -- & 0 & 0.029 & -- & -- & -- & --\\
Sequential boosting & 2 & -- & 296\,352 & 0.346 & 0.673 & 6.33 & 149$^\dagger$ & --\\
Block relaxation & 2 & -- & 16 & 0.196 & 0.211 & 0.451 & 8.32 & --\\
Parareal--Jacobi, $Q=4$ & 12 & 5 & 35 & 0.151 & 0.159 & 0.203 & 2.22 & --\\
Parareal--Jacobi, $Q=8$ & 12 & 1 & 19 & 0.111 & 0.122 & 0.148 & 1.49 & --\\
\midrule
\multicolumn{9}{@{}l}{\emph{Superconductivity data ($p=81$), coordinate learner}}\\
Sequential boosting & 1 & -- & 0 & 0.132 & -- & -- & -- & --\\
Sequential boosting & 2 & -- & 296\,352 & 0.672 & 1.02 & 6.77 & 149$^\dagger$ & 1486$^\dagger$\\
Block relaxation & 2 & -- & 58 & 1.78 & 2.05 & 6.61 & 152$^\dagger$ & 153$^\dagger$\\
Parareal--Jacobi, $Q=4$ & 12 & 16 & 101 & 1.52 & 1.52 & 2.47 & 30.8$^\dagger$ & 31.6$^\dagger$\\
Parareal--Jacobi, $Q=8$ & 12 & 10 & 109 & 1.89 & 1.93 & 3.03 & 39.5$^\dagger$ & 40.5$^\dagger$\\
\midrule
\multicolumn{9}{@{}l}{\emph{Superconductivity data ($p=81$), residual-fitting learner}}\\
Sequential boosting & 1 & -- & 0 & 0.140 & -- & -- & -- & --\\
Sequential boosting & 2 & -- & 296\,352 & 0.673 & 1.02 & 6.77 & 149$^\dagger$ & 1486$^\dagger$\\
Block relaxation & 2 & -- & 46 & 1.61 & 1.79 & 5.41 & 121$^\dagger$ & 121$^\dagger$\\
Parareal--Jacobi, $Q=4$ & 12 & 11 & 71 & 1.31 & 1.37 & 1.93 & 21.9$^\dagger$ & 22.6$^\dagger$\\
Parareal--Jacobi, $Q=8$ & 12 & 9 & 99 & 1.86 & 1.93 & 2.87 & 36.1$^\dagger$ & 37.0$^\dagger$\\
\bottomrule
\end{tabular}
\end{table}

\begin{figure}[htbp]
\centering
\includegraphics[width=\linewidth]{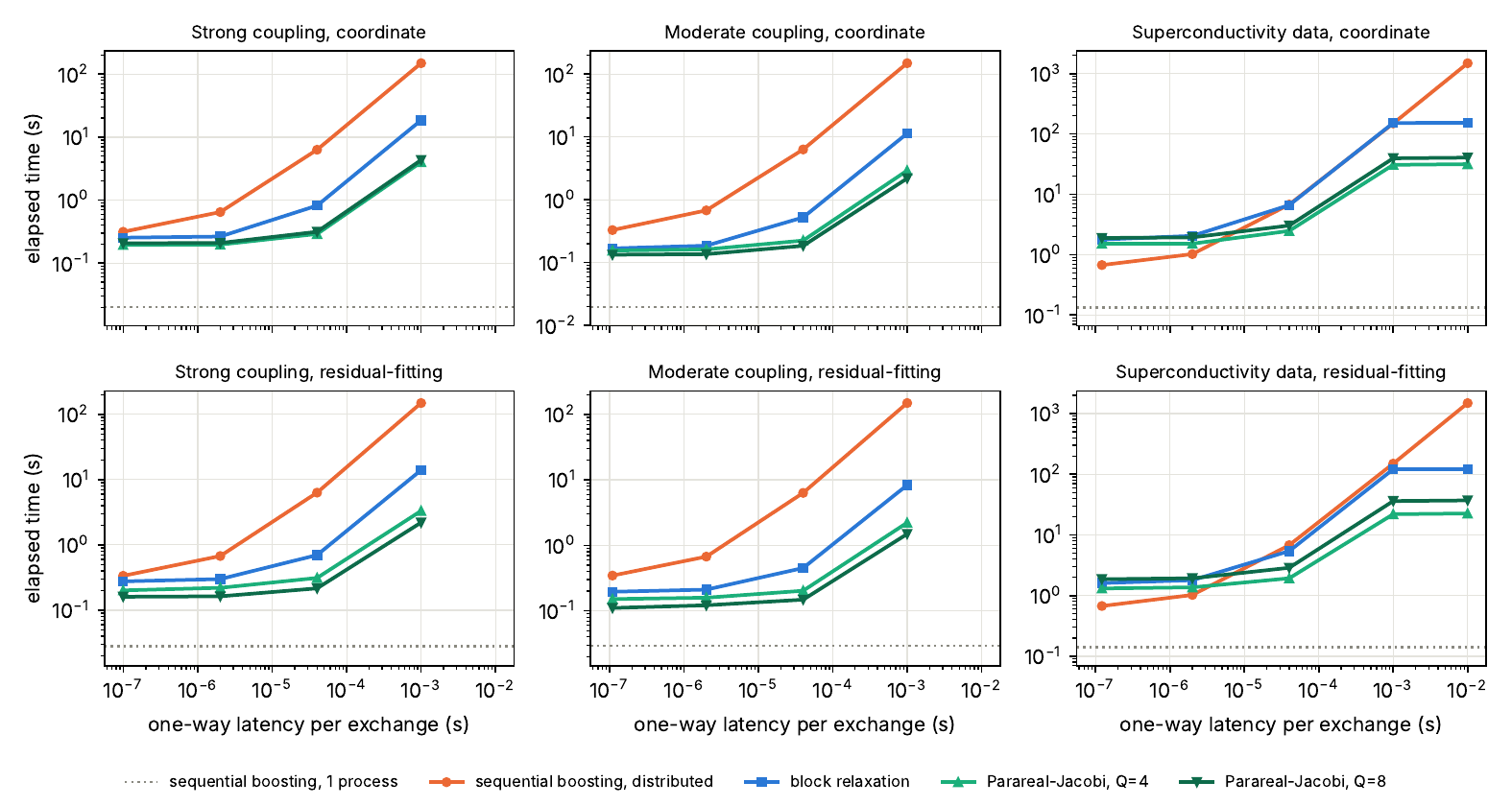}
\caption{Elapsed time against the one-way latency per exchange, from the data of Table~\ref{tab:dist}. Runs without emulation are plotted at the measured native latency. Dotted line: sequential boosting on one process.}
\label{fig:latency}
\end{figure}

Table~\ref{tab:dist} and Figure~\ref{fig:latency} report the elapsed times. With shared memory and with the latency of a high-performance interconnect, Parareal--Jacobi is the fastest distributed method on the synthetic designs, $1.6$ to $5.5$ times faster than distributed sequential boosting, and it is faster than block relaxation in all configurations, by a factor between $1.2$ and $1.8$.

From $40\,\mu$s on, the $N=296\,352$ synchronizations of distributed sequential boosting dominate its elapsed time, which is $6.3$ to $6.8$\,s at $40\,\mu$s, $149$\,s at $1$\,ms and $1486$\,s at $10$\,ms, almost entirely spent waiting. On the synthetic designs, with the better of $Q=4$ and $Q=8$, Parareal--Jacobi takes $0.15$ to $0.29$\,s at $40\,\mu$s and $1.5$ to $4.0$\,s at $1$\,ms. It is thus $22$ to $43$ times faster than distributed sequential boosting at $40\,\mu$s and $37$ to $100$ times faster at $1$\,ms, and $2.8$ to $3.2$ and $4.6$ to $6.4$ times faster than block relaxation. On the real data, it is faster than distributed sequential boosting by factors of $2.7$ to $3.5$ at $40\,\mu$s, $4.9$ to $6.8$ at $1$\,ms and $47$ to $66$ at $10$\,ms, and faster than block relaxation by factors of $2.7$ to $2.8$, $4.9$ to $5.5$ and $4.8$ to $5.4$.

The volume of the exchanges matters as much as their number. A sweep of block relaxation sends the waveforms of the other process over the whole interval $[0,T]$. On the real data this amounts to about $95$\,MB, that is $2.5$\,s at $300$\,Mbit/s, so that at $1$\,ms block relaxation is not faster than distributed sequential boosting, with $152$ and $121$\,s against $149$\,s, although it exchanges data more than $5\,000$ times less often. In Parareal--Jacobi, each exchange concerns a single subinterval and all subintervals communicate at the same time, which, under the assumption of independent links, divides the volume on the critical path by $M$. If instead all exchanges between the two groups of blocks shared a single link, for instance between two sites, the volume sent through that link after a sweep of all subintervals would be the same as after one sweep of block relaxation. The bandwidth term would then be proportional to the total number of sweeps $S_P$ rather than to $S_P/M$, and the comparison with block relaxation in the bandwidth-limited cases would be governed by $S_P$ and $S_J$, which are reported in Tables~\ref{tab:c08}--\ref{tab:supercond}; the latency term is not affected. On the real data with $M=6$, four sweeps per iteration are faster than eight, because they need fewer sweeps in total, as in Table~\ref{tab:supercond}. On the synthetic designs, eight sweeps per iteration are faster, except for the coordinate learner in the strongly coupled design.

\FloatBarrier

\bibliographystyle{plainnat}
\bibliography{po_references}

\begin{thebibliography}{29}
\providecommand{\natexlab}[1]{#1}
\providecommand{\url}[1]{\texttt{#1}}
\expandafter\ifx\csname urlstyle\endcsname\relax
  \providecommand{\doi}[1]{doi: #1}\else
  \providecommand{\doi}{doi: \begingroup \urlstyle{rm}\Url}\fi

\bibitem[B{\"u}hlmann(2006)]{Buhlmann2006}
P.~B{\"u}hlmann.
\newblock Boosting for high-dimensional linear models.
\newblock \emph{The Annals of Statistics}, 34\penalty0 (2):\penalty0 559--583,
  2006.

\bibitem[B{\"u}hlmann and Hothorn(2007)]{BuhlmannHothorn2007}
P.~B{\"u}hlmann and T.~Hothorn.
\newblock Boosting algorithms: Regularization, prediction and model fitting.
\newblock \emph{Statistical Science}, 22\penalty0 (4):\penalty0 477--505, 2007.

\bibitem[B{\"u}hlmann and Yu(2003)]{BuhlmannYu2003}
P.~B{\"u}hlmann and B.~Yu.
\newblock Boosting with the {$L_2$} loss: Regression and classification.
\newblock \emph{Journal of the American Statistical Association}, 98:\penalty0
  324--339, 2003.

\bibitem[Bui(2026)]{BuiParareal2026}
D.~Q. Bui.
\newblock Parareal approximation of stochastic {$L^2$}-boosting, 2026.
\newblock URL \url{http://arxiv.org/abs/2611.27237}.

\bibitem[Bui and Esstafa(2026)]{BuiEsstafaJoint2026}
D.~Q. Bui and Y.~Esstafa.
\newblock Statistical--algorithmic phase transitions in stochastic
  {$L^2$}-boosting, 2026.
\newblock URL \url{https://hal.science/hal-05758187}.

\bibitem[Bui et~al.(2022)Bui, Japhet, Maday, and
  Omnes]{BuiJaphetMadayOmnes2022}
D.~Q. Bui, C.~Japhet, Y.~Maday, and P.~Omnes.
\newblock Coupling {Parareal} with optimized {Schwarz} waveform relaxation for
  parabolic problems.
\newblock \emph{SIAM Journal on Numerical Analysis}, 60\penalty0 (3):\penalty0
  913--939, 2022.

\bibitem[Cheng et~al.(2021)Cheng, Fan, Jin, Liu, Chen, Papadopoulos, and
  Yang]{ChengEtAl2021}
K.~Cheng, T.~Fan, Y.~Jin, Y.~Liu, T.~Chen, D.~Papadopoulos, and Q.~Yang.
\newblock {SecureBoost}: A lossless federated learning framework.
\newblock \emph{IEEE Intelligent Systems}, 36\penalty0 (6):\penalty0 87--98,
  2021.

\bibitem[Dombry and Duchamps(2024)]{DombryDuchamps2024}
C.~Dombry and J.-J. Duchamps.
\newblock Infinitesimal gradient boosting.
\newblock \emph{Stochastic Processes and their Applications}, 170:\penalty0
  104310, 2024.

\bibitem[Dombry and Esstafa(2024)]{DombryEsstafa2024}
C.~Dombry and Y.~Esstafa.
\newblock The vanishing learning rate asymptotic for linear {$L^2$}-boosting.
\newblock \emph{ESAIM: Probability and Statistics}, 28:\penalty0 227--257,
  2024.

\bibitem[Frey et~al.(2024)Frey, Shanks, B{\"o}ing, and
  Ap{\'o}stolo]{FreyEtAl2024}
M.~Frey, D.~Shanks, S.~B{\"o}ing, and R.~F.~G. Ap{\'o}stolo.
\newblock On the performance of two-sided {MPI}, {MPI-3} {RMA} and {SHMEM} in a
  {Lagrangian} particle cluster algorithm.
\newblock arXiv:2408.15348, 2024.

\bibitem[Friedman(2002)]{Friedman2002}
J.~H. Friedman.
\newblock Stochastic gradient boosting.
\newblock \emph{Computational Statistics \& Data Analysis}, 38:\penalty0
  367--378, 2002.

\bibitem[Fu et~al.(2022)Fu, Miao, Jiang, Xue, and Cui]{FuEtAl2022}
F.~Fu, X.~Miao, J.~Jiang, H.~Xue, and B.~Cui.
\newblock Towards communication-efficient vertical federated learning training
  via cache-enabled local updates.
\newblock \emph{Proceedings of the VLDB Endowment}, 15\penalty0 (10):\penalty0
  2111--2120, 2022.

\bibitem[Gander and Halpern(2007)]{GanderHalpern2007}
M.~J. Gander and L.~Halpern.
\newblock Optimized {Schwarz} waveform relaxation methods for advection
  reaction diffusion problems.
\newblock \emph{SIAM Journal on Numerical Analysis}, 45:\penalty0 666--697,
  2007.

\bibitem[Gander and Stuart(1998)]{GanderStuart1998}
M.~J. Gander and A.~M. Stuart.
\newblock Space-time continuous analysis of waveform relaxation for the heat
  equation.
\newblock \emph{SIAM Journal on Scientific Computing}, 19:\penalty0 2014--2031,
  1998.

\bibitem[Gander and Vandewalle(2007)]{GanderVandewalle2007}
M.~J. Gander and S.~Vandewalle.
\newblock Analysis of the {Parareal} time-parallel time-integration method.
\newblock \emph{SIAM Journal on Scientific Computing}, 29:\penalty0 556--578,
  2007.

\bibitem[Gander et~al.(2013)Gander, Jiang, and Li]{GanderJiangLi2013}
M.~J. Gander, Y.-L. Jiang, and R.-J. Li.
\newblock {Parareal} {Schwarz} waveform relaxation methods.
\newblock In \emph{Domain Decomposition Methods in Science and Engineering XX},
  volume~91 of \emph{Lecture Notes in Computational Science and Engineering},
  pages 451--458. Springer, Berlin, Heidelberg, 2013.

\bibitem[Gander et~al.(2019)Gander, Jiang, and Song]{GanderJiangSong2019}
M.~J. Gander, Y.-L. Jiang, and B.~Song.
\newblock A superlinear convergence estimate for the {Parareal} {Schwarz}
  waveform relaxation algorithm.
\newblock \emph{SIAM Journal on Scientific Computing}, 41:\penalty0
  A1148--A1169, 2019.

\bibitem[Hamidieh(2018{\natexlab{a}})]{Hamidieh2018}
K.~Hamidieh.
\newblock A data-driven statistical model for predicting the critical
  temperature of a superconductor.
\newblock \emph{Computational Materials Science}, 154:\penalty0 346--354,
  2018{\natexlab{a}}.

\bibitem[Hamidieh(2018{\natexlab{b}})]{UCISupercond}
K.~Hamidieh.
\newblock Superconductivity data.
\newblock UCI Machine Learning Repository, 2018{\natexlab{b}}.

\bibitem[Hofner et~al.(2014)Hofner, Mayr, Robinzonov, and
  Schmid]{HofnerEtAl2014}
B.~Hofner, A.~Mayr, N.~Robinzonov, and M.~Schmid.
\newblock Model-based boosting in {R}: A hands-on tutorial using the {R}
  package mboost.
\newblock \emph{Computational Statistics}, 29:\penalty0 3--35, 2014.

\bibitem[Jaggi et~al.(2014)Jaggi, Smith, Tak{\'a}{\v c}, Terhorst, Krishnan,
  Hofmann, and Jordan]{JaggiEtAl2014}
M.~Jaggi, V.~Smith, M.~Tak{\'a}{\v c}, J.~Terhorst, S.~Krishnan, T.~Hofmann,
  and M.~I. Jordan.
\newblock Communication-efficient distributed dual coordinate ascent.
\newblock In \emph{Advances in Neural Information Processing Systems 27}, pages
  3068--3076, 2014.

\bibitem[Kim and Pollard(1990)]{KimPollard1990}
J.~Kim and D.~Pollard.
\newblock Cube root asymptotics.
\newblock \emph{The Annals of Statistics}, 18\penalty0 (1):\penalty0 191--219,
  1990.

\bibitem[Lions et~al.(2001)Lions, Maday, and Turinici]{LionsMadayTurinici2001}
J.-L. Lions, Y.~Maday, and G.~Turinici.
\newblock R{\'e}solution d'{EDP} par un sch{\'e}ma en temps
  {``}parar{\'e}el{''}.
\newblock \emph{Comptes Rendus de l'Acad{\'e}mie des Sciences, S{\'e}rie I},
  332:\penalty0 661--668, 2001.

\bibitem[Maday and Turinici(2005)]{MadayTurinici2005}
Y.~Maday and G.~Turinici.
\newblock The {Parareal} in time iterative solver: a further direction to
  parallel implementation.
\newblock In \emph{Domain Decomposition Methods in Science and Engineering},
  volume~40 of \emph{Lecture Notes in Computational Science and Engineering},
  pages 441--448. Springer, Berlin, Heidelberg, 2005.

\bibitem[Phanekham and Jones(2020)]{PhanekhamJones2020}
D.~Phanekham and R.~Jones.
\newblock Using netperf and ping to measure network latency.
\newblock Google Cloud Blog,
  \url{https://cloud.google.com/blog/products/networking/using-netperf-and-ping-to-measure-network-latency},
  2020.

\bibitem[Richt{\'a}rik and Tak{\'a}{\v c}(2016)]{RichtarikTakac2016}
P.~Richt{\'a}rik and M.~Tak{\'a}{\v c}.
\newblock Distributed coordinate descent method for learning with big data.
\newblock \emph{Journal of Machine Learning Research}, 17\penalty0
  (75):\penalty0 1--25, 2016.

\bibitem[Smith et~al.(2018)Smith, Forte, Ma, Tak{\'a}{\v c}, Jordan, and
  Jaggi]{SmithEtAl2018}
V.~Smith, S.~Forte, C.~Ma, M.~Tak{\'a}{\v c}, M.~I. Jordan, and M.~Jaggi.
\newblock {CoCoA}: A general framework for communication-efficient distributed
  optimization.
\newblock \emph{Journal of Machine Learning Research}, 18\penalty0
  (230):\penalty0 1--49, 2018.

\bibitem[Wang et~al.(2023)Wang, Gai, Yu, Zhu, Meng, and Xiao]{WangEtAl2023}
S.~Wang, K.~Gai, J.~Yu, L.~Zhu, W.~Meng, and B.~Xiao.
\newblock {EASTER}: Embedding aggregation-based heterogeneous models training
  in vertical federated learning.
\newblock arXiv:2310.13367, 2023.

\bibitem[Yao et~al.(2007)Yao, Rosasco, and
  Caponnetto]{YaoRosascoCaponnetto2007}
Y.~Yao, L.~Rosasco, and A.~Caponnetto.
\newblock On early stopping in gradient descent learning.
\newblock \emph{Constructive Approximation}, 26:\penalty0 289--315, 2007.

\end{thebibliography}

\end{document}